\documentclass[prb, aps, twocolumn, floats, showpacs, superscriptaddress]{revtex4-2}
\usepackage[latin3]{inputenc}
\usepackage[makeroom]{cancel}
\usepackage{graphicx}
\usepackage{amsmath}
\usepackage{physics}
\usepackage{dsfont}
\usepackage{epstopdf}
\usepackage{amsfonts}
\usepackage{amssymb}
\usepackage{xcolor}
\usepackage{graphics} 
\usepackage{dcolumn}
\usepackage{bm}
\usepackage{array}
\usepackage{appendix}
\usepackage{nicefrac}
\usepackage{cellspace} 
\usepackage[left=2cm,right=2cm,top=2cm,bottom=2cm]{geometry}
\usepackage[normalem]{ulem}
\RequirePackage[
   hyperindex,colorlinks,bookmarksnumbered,
   plainpages=true,pdfstartview=FitH]{hyperref}
\hypersetup{linkcolor=blue,urlcolor=blue,citecolor=blue}

\begin{document}
\title{
Linear-response theory for general non-Fermi-liquid noise in a tunnel junction
 }
\author{Andrei I. Pavlov}
\email{andrei.pavlov@kit.edu}
\affiliation{TKM, Karlsruhe Institute of Technology, 76131 Karlsruhe, Germany}
\author{Mikhail N. Kiselev}
\affiliation{The Abdus Salam International Centre for Theoretical Physics, Strada Costiera 11, I-34151 Trieste, Italy}

\begin{abstract}
We develop a linear-response theory for all types of zero-frequency noise in a tunnel junction connecting two arbitrary non-Fermi liquids. We derive general conditions for noise reciprocity relations, connecting components of charge, mixed and heat noise, in an arbitrary tunnel junction device. For a broad class of systems, we derive universal ratios between different components of currents and noises that constitute the noise counterparts of the generalized Wiedemann-Franz law. These results demonstrate how non-Fermi-liquid tunnel junctions can boost or suppress absolute and relative values of different currents and noises comparing to a setup involving at least one Fermi liquid. 
Our findings put non-Fermi liquid systems as useful probes to other systems that can magnify their features comparing to a metallic lead probe. 
\end{abstract}
\maketitle

\section{Introduction}
Linear-response transport observables are common tools for investigating properties of condensed matter systems. Current observables are used to characterize quantum dots \cite{GoldhaberGordon1998, GoldhaberGordon1998b, Godijin1999, Perrin2013, Dani2022}, study Kondo physics \cite{Scheibner2005, Iftikhar2015, Iftikhar2018, Borzenets2020, Piquard2023}, probe entropy of many-body systems \cite{Kleeorin2019, Han2022}. Such observables may exhibit underlying universalities, with the Wiedemann-Franz law being a prominent example. It connects charge and heat conductances in a universal manner as long as the investigated system satisfies specific conditions on its microscopic properties that manifest in the mesoscopic observables. Generalizations of the Wiedemann-Franz law go beyond the Fermi liquid paradigm \cite{vanDalum2020, Kiselev2023} and are used to analyze strange metals and other strongly interacting systems \cite{Vavilov2005, Stangier2022}. At the same time, the currents do not provide complete information about a measured system, so noise probes are actively utilized for gaining additional insights into the systems and investigating specific microscopic hallmarks that appear only in noise under various biases \cite{Barthold2006, Yamauchi2011, Chen2023, Wang2024, Zhang2025b}. Within the linear response theory, there are three types of noise, corresponding to correlators of charge current, heat current and their mixed cross-correlator. All these noises can be induced by either voltage (shot noise \cite{Martin2005, Popoff2022}) or temperature (delta-T noise \cite{Lumbroso2018, Sivre2019}) bias in the system on top of the equilibrium thermal noise. 

In recent years, tunnel-junction setups were extensively studied for currents properties in non-Fermi liquids (nFLs), establishing linear-response current signatures for integer \cite{Stabler2023} and  fractional quantum Hall devices \cite{RouraBas2018, Zhang2026}, coupled charge Kondo devices \cite{Nguyen2024}, Majorana wires and Majorana boxes \cite{Buccheri2022a, Buccheri2022b}. In many cases, the present experimental realizations of theoretical proposals are challenging, so additional observables can serve as smoking gun signatures or independent cross-checks where currents measurements are not sufficient. A recent work \cite{Pavlov2025a} presented the unified theory for the linear-response noise that established noise reciprocity relations, conceptually extending Onsager's reciprocity \cite{Onsager1931}, and demonstrating that the Wiedemann-Franz law is just one manifestation of a deeper universality that relates different components of currents and noises to each other. These results were obtained under the assumption that one of the systems in the setup is a Fermi liquid (FL) that is used to probe another system. This picture is representative of a typical scanning tunneling microscopy (STM) experimental setups \cite{Larocque2020, Tamir2022, Farahi2023}. However, many examples cited above, as well as recent experimental works \cite{Karimi2018, Karimi2020} with superconducting leads, manifestly involve nFLs on both sides of the junction. 
As a crucial difference to the tunnel junction device involving at least one FL system, the transmission coefficient for a general nFL-nFL case acquires nontrivial dependence on the chemical potential difference between the two systems and on their respective temperatures, i. e., it becomes sensitive to applied voltage and temperature biases. This is in contrast to currents, where it is never a problem for the weak-tunneling regime, since the corrections from the transmission coefficient bias shift are of higher orders comparing to the ones from distribution functions. Whenever at least one of the involved system is a FL approximated by a constant density of states (DOS), which is temperature- and voltage-independent, the biases can be gauged out of the transmission coefficient to distribution functions. However, this is not possible for a general nFL-nFL case. 

In the present work, we address this problem and establish a unified linear-response noise theory for arbitrary systems in the tunneling setup. Unlike the currents, the noise results are affected by a choice of the reference frame for the measurements and biases, as we detail below, so we derive general transformation rules for switching the reference frames. We further generalize the noise reciprocity relations to the nFL-nFL regime and detail conditions for them to hold. With an additional assumption of conformal scalings in the system (which holds asymptotically for charge Kondo devices, integer and fractional quantum Hall systems, Sachdev-Ye-Kitaev (SYK) dots), we explicitly derive universal noise relations that form rational fractions constructed from the scaling exponents of the systems. 
Beyond general interest to noise arising in coupled nFL setups, we argue that utilizing a properly designed nFL with known properties as a probing tool instead of a conventional FL system can provide better resolution of the signal in the STM-like experiments. \\

\begin{figure}[t]
\center
\includegraphics[width=1.\columnwidth]{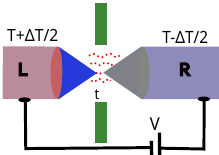} 
\caption{Considered setup: Two arbitrary systems, L (left) and R (right), are coupled through a weak tunnel junction with tunneling amplitude $t$. The device is kept under voltage bias $V$ and temperature difference $\Delta T$.}
\label{fig:setup}
\end{figure}

We address the setup of two arbitrary systems (which are not necessarily Fermi liquids) coupled through a weak tunnel junction, as illustrated in Fig. \ref{fig:setup}. We assume that voltage and temperature biases can be applied to the junction. 

Our paper is structured as follows. To build up the intuition for what follows, we start with a brief derivation of the linear-response theory for tunneling transport between two systems for charge and heat currents in Section \ref{sec:currents}. Within this derivation, we point out the conditions under which the currents satisfy the generalized Wiedemann-Franz law and derive ``magic" Lorenz numbers for two conformal systems \cite{Kiselev2023}. After that we apply this approach to all zero-frequency linear-response types of noise and provide general expressions for them in Section \ref{sec:noise}. This separates equilibrium nFL noise from the weak-bias contributions that are absent in transport between two similar systems. We demonstrate that these general results exactly reproduce the known limiting case of a Fermi-liquid contact coupled to an arbitrary system. Following the general idea of \cite{Pavlov2025a}, we derive the noise reciprocity relations in Section \ref{sec:reciprocity} and universal noise ratios for two coupled non-Fermi liquids whenever the DOS of the systems are single scale (conformal) functions in Section \ref{sec:universalR}. We discuss the derived results in Section \ref{sec:magnification} to demonstrate how an nFL probe can boost the transport signatures of a probed system compared with those obtained using a conventional Fermi liquid (metallic) probe.

\section{Currents in a tunnel junction}
\label{sec:currents}
Let us consider two systems, L(eft) and R(ight) connected through a weak tunnel junction. Everywhere, we use the units $e=\hbar=k_B=v_F=1$. As a convention choice, we symmetrize the systems with respect to the biases, choosing the reference temperature and chemical potential to be average of their values in both systems, 
\begin{align}
\mu_{L/R}=\pm\frac{V}{2}, \,\,\,
T_{L/R}=T\pm\frac{\Delta T}{2}.
\end{align}
Without loss of generality, let us assume that the charge and heat probes are taken in the left lead (which means we use it as a probe to investigate the right system). 
The expression for currents under this choice becomes
\begin{align} \label{currents}
    I_{c/h}=\int d\varepsilon \left(\varepsilon-\frac{V}{2}\right)^n\mathcal{T}(\varepsilon,T)\left(f_L-f_R\right).
\end{align}
Here, $I_{c}$ and $I_h$ with $n=\{0,1\}$ respectively are charge and heat currents transferred through the junction \cite{Pekola2021}. This ``Fermi golden rule" formula gives the leading contribution tunnel junction currents in arbitrary systems \cite{Kamenev2005}, the transmission coefficient $\mathcal{T}(\varepsilon, T)$ depends on the local DOS in both systems \cite{Andreev2002, Nguyen2010}. In a general case, it can be energy- and temperature-dependent (it is constant for two Fermi-liquids). $f_{L/R}$ are Fermi-Dirac distribution functions in Left and Right leads, $f_{L/R}=\left(e^{\frac{\varepsilon-\mu_{L/R}}{T_{L/R}}}+1\right)^{-1}$. This description holds even beyond the Fermi-liquid regime, all the interaction effects result in the effective DOS renormalization of $\mathcal{T}(\varepsilon, T)$. 
In the following, we introduce the shorthand notation $\tilde{F}\equiv f_L-f_R$ as the difference between Fermi-Dirac distributions in Left and Right leads.\\
Let us consider the linear response regime. For currents due to the voltage bias or the temperature bias, we have
\begin{align} 
 \nonumber   I_{c/h}^{(V)}&=\int d\varepsilon \varepsilon^n\mathcal{T}^{\,\prime}_{V}\left(\varepsilon,0\right)\tilde{F}(\varepsilon,0)V&\\ \label{currentC} &+\int d\varepsilon \varepsilon^n\mathcal{T}\left(\varepsilon,0\right)\tilde{F}^{\,\prime}_V(\varepsilon,0)V,&
\end{align}
\begin{align} 
 \nonumber
   I_{c/h}^{(\Delta T)}&=\int d\varepsilon \varepsilon^n\mathcal{T}^{\,\prime}_{\Delta T}\left(\varepsilon,0\right)\tilde{F}(\varepsilon,0)\Delta T& \\ \label{currentH} &+\int d\varepsilon \varepsilon^n\mathcal{T}\left(\varepsilon,0\right)\tilde{F}^{\,\prime}_{\Delta T}(\varepsilon,0)\Delta T &
\end{align} 
with derivatives
\begin{align}
  \nonumber  &\tilde{F}(\varepsilon,0)=0,\,\,\, \tilde{F}_V^{\,\prime}(\varepsilon,0)=\frac{1}{4T}\frac{1}{\cosh^2\frac{\varepsilon}{2T}},&\\ &\tilde{F}_{\Delta T}^{\,\prime}(\varepsilon,0)=\frac{\varepsilon}{4T^2}\frac{1}{\cosh^2\frac{\varepsilon}{2T}}.&
\end{align}
and the derivatives of the transmission coefficient with respect to corresponding biases are $\mathcal{T}^{\,\prime}_{x}=\left.\frac{\partial}{\partial x}\mathcal{T}\right\vert_{x=0}$.\\
The first term in Eqs. (\ref{currentC}), (\ref{currentH}) identically vanishes, so only the second term contributes. Therefore, the linear-response currents are not sensitive to the bias-induced shifts in the DOS (naturally, it is not so beyond linear response). Nevertheless, we kept this term explicit in our derivation as the same effects will be important later in the expressions for noises. \\
Linearized currents (\ref{currentC}), (\ref{currentH}) immediately provide linear response transport coefficients in terms of Onsager integrals $\mathcal{L}_n$ \cite{Onsager1931, Benenti2017}. 
\begin{align} \renewcommand\arraystretch{1.3}
\label{LCoeff}    \begin{pmatrix}
        I_c \\ I_h
    \end{pmatrix}=\begin{pmatrix}
        \mathcal{L}_0 & \frac{1}{T}\mathcal{L}_1\\
        \mathcal{L}_1 & \frac{1}{T}\mathcal{L}_2
    \end{pmatrix} \begin{pmatrix}
         V \\ \Delta T
    \end{pmatrix},
\end{align}
$G_0=\mathcal{L}_0$ is charge conductance, $G_T=\frac{1}{T}\mathcal{L}_1$ is thermoelectric coefficient, $G_H=\frac{1}{T}\mathcal{L}_2$ is heat conductance.
We derive the Onsager integrals for two arbitrary non-Fermi liquids in Appendix \ref{sec:appA}. In short, this derivation is done by expressing the transmission coefficient through the DOS $\nu_{L,R}(\varepsilon)$ of both systems $\mathcal{T}\left(\varepsilon,0\right)=G_C\nu_L(\varepsilon)\nu_R(\varepsilon)$ (where we absorbed tunneling amplitudes through the barrier $t$ into the conductance quantum in the weak tunneling limit, $G_C=2\pi |t|^2$). In many cases, calculations of the DOS are simplified in the time domain, so below we switch to time-dependent correlators for evaluating the transport coefficients. The finite temperature DOS can be expressed through the Green's functions in the Matsubara time representation analytically continued to real time with a contour shift $\tau\rightarrow \frac{1}{2T}+\textit{i}t$ as detailed in \cite{Matveev2002},
\begin{align} \label{DoSt}
    \nu_i(\varepsilon)=-\frac{1}{\pi}\cosh\left(\frac{\varepsilon}{2T}\right)\int d t \mathcal{G}_i\left(\frac{1}{2T}+\textit{i}t\right)e^{\textit{i}\varepsilon t},
\end{align}
$\mathcal{G}_{L,R}(\tau)$ are imaginary time two-point correlators in left and right systems. However, this Green's function can be corrected by four-point processes even in a weak tunneling limit in situations when inelastic processes become important for tunneling (e. g., in the Coulomb blockade problems \cite{Altland2019,Pavlov2020}). The general-case transport integrals are
\begin{align}
\mathcal{L}_n=\frac{G_C}{2\pi T}\int dt \mathcal{G}_L\left(\frac{1}{2T}+\textit{i}t\right)\left(-\textit{i}\partial_t\right)^n\mathcal{G}_R\left(\frac{1}{2T}-\textit{i}t\right), \label{transportingetrals}
\end{align}
the derivatives can be redistributed between the multipliers through integration by parts to produce equivalent expressions. What is important in Eq. (\ref{transportingetrals}), these expressions are local in time. These expressions are equivalent to the ones that were derived for transport coefficients of coupled charge Kondo circuits in \cite{Kiselev2023}. The considered time-representation is useful for a large variety of systems \cite{Parcollet1998, Faulkner2011} where the correlation function takes the form
\begin{align} \label{GFconf}
\mathcal{G}\left(\frac{1}{2T}+\textit{i t}\right)\sim -\left(\frac{\pi T}{\cosh\left(\pi T t\right)}\right)^{\alpha}\frac{f(\pi T t,\mathcal{E})}{\Lambda^\alpha},
\end{align}
here, $f(\pi T t,\mathcal{E})$ is a function of the spectral-asymmetry parameter, responsible for the particle-hole asymmetry in the system. This correlator contains an additional constant prefactor $\Lambda$ with dimension of energy, which is related to the UV-scale cut-off for the conformal theory and ensures correct dimensionality of the correlator. E.g., for charge Kondo systems it is the charging energy $E_C$; and for the SYK system, it is the variance $J$ of the $4-$body random interactions \cite{Sachdev2015, Altland2019}. We omit this prefactor from now on, as it can be absorbed into the redefined $G_C$. We assumed here that the correlator (\ref{transportingetrals}) depends on time only through the product with temperature, $\pi T t$. This assumption typically holds for the conformal systems without additional energy scales, however, it may be broken by, e. g., the Coulomb blockade effects \cite{Altland2019}, a finite Kondo resonance width \cite{Nguyen2026}, or the scale of mesoscopic fluctiations \cite{Vavilov2005}. In the particle-hole symmetric regime $f(t,0)\rightarrow 1$. The power $\alpha$ is related to the scaling dimension of the correlators, with $\alpha=1$ corresponding to free fermions. $\alpha \in [1,3]$ ($\alpha=1+\frac{2}{N}$) describes the $N$-channel charge Kondo devices \cite{Kiselev2023}, integer quantum Hall devices with $N$ edge states \cite{Stabler2023}; Laughlin fractional quantum Hall devices (particles tunneling through the junction are electrons) \cite{RouraBas2018, Zhang2025, Zhang2025b} have $\alpha=\frac{1}{\nu}$ ($\nu\leq 1$ is the fractional filling factor); $\alpha\in [0,1]$ can be realized in an SYK dot in the conformal regime and its generalizations  \cite{Chowdhury2022, Pavlov2026b}. For any of these systems comprising the junction device, the ratio between charge and heat has a universal value at particle-hole symmetry (or for arbitrary spectral symmetry at sufficiently low temperatures) \cite{Pavlov2025a}. This universality constitutes the generalized Wiedemann-Franz law \cite{vanDalum2020, Kiselev2023,Pavlov2025a} $\frac{\mathcal{L}_2}{T^2\mathcal{L}_0}=L_0R_L$, where $L_0=\frac{\pi^2}{3}$ is the Lorenz number, $R_L$ is the Lorenz ratio that accounts for deviations from the Fermi-liquid case. Assuming that both systems follow the scaling Eq. (\ref{GFconf}) (although with different exponents $\alpha$, $\beta$), we have the Lorenz ratio
\begin{align} \label{RL}
    R_L=\frac{3 \alpha \beta}{1+\alpha+\beta},
\end{align}
as is detailed in Appendix \ref{sec:appA}. In a FL-nFL junction, the Lorenz ratio is bounded from above \cite{Karki2020}. For instance, for charge Kondo devices, the Lorenz ratio has an upper bound $\frac{27}{7}$ that is achieved for two coupled single-channel charge-Kondo devices \cite{Kiselev2023}. However, the Lorenz ratio has no fundamental upper bound in principle. Indeed, the scaling exponents $\alpha$ and $\beta$ can be arbitrarily large in the FQH devices realizing Laughlin states, since the fractional filling $\nu=\frac{1}{2n+1}$ ($n$ is a positive integer) can be an arbitrarily small fraction. For example, the tunnel junction between two $\nu=\frac{1}{9}$ FQH edges separated by vacuum is characterized by the Lorenz ratio $R_L=\frac{243}{19}$ ($\alpha=\beta=9$).
\section{Noise in two non-Fermi liquids}
\label{sec:noise}
In this section, we proceed to the consideration of the zero-frequency noise. We are interested in the linear response regime for a weak tunnel junction. In this regime, the expression for noise can be approximated \cite{Pavlov2025a} as
\begin{widetext}
\begin{align} \label{Slexpr}
S_{c/m/h}=G_C\int d\varepsilon\left(\varepsilon-\frac{V}{2}\right)^l\nu_L\left(\varepsilon-\frac{V}{2}\right)\nu_R\left(\varepsilon+\frac{V}{2}\right)\left[f_R(1-f_R)+f_L(1-f_L)+(f_L-f_R)^2\right],
\end{align}
\end{widetext}
charge ($c$), mixed ($m$) and heat ($h$) noise correspond to $l=0,1,2$. 

For noise, the energy shift of the transmission coefficient due to biases is not negligible even in the linear response regime in contrast to currents Eqs. (\ref{currentC}), (\ref{currentH}). With a shorthand notation $F=f_R(1-f_R)+f_L(1-f_L)$, we have
\begin{align} \label{Fcoeff}
F(\varepsilon,V)=\frac{1}{4\cosh^2\left(\frac{\varepsilon-\frac{V}{2}}{2T_L}\right)}+\frac{1}{4\cosh^2\left(\frac{\varepsilon+\frac{V}{2}}{2T_R}\right)}.
\end{align}
This term is positive even in the absence of biases, resulting in the equilibrium (a.k.a. Johnson-Nyquist) noise. If the transmission coefficient does not depend on the biases, the noise due to biases arises from the Taylor expansion of Eq. (\ref{Fcoeff}), which starts from the quadratic terms (with exception of mixed and heat voltage-induced noise components, that have linear contributions proportional to equilibrium noise due to the voltage shift of the heat current \cite{Pekola2021}). This is typical for the symmetrized setups, with charge shot noise being proportional to $V^2$ and delta-T noise proportional to $(\Delta T)^2$ \cite{Zhang2022}. The transmission coefficient dependence on the biases, however, introduces an additional component of noise which is linear in biases even in the symmetrized configuration.
Let us introduce the Wronskians
\begin{align} \label{WrV}
W_{\varepsilon}[\nu_L,\nu_R]=\begin{vmatrix}
\nu_L & \nu_R\\
\frac{\partial \nu_L}{\partial \varepsilon}& \frac{\partial \nu_R}{\partial \varepsilon}
\end{vmatrix},\,\,\, W_T[\nu_L,\nu_R]=\begin{vmatrix}
\nu_L & \nu_R\\
\frac{\partial \nu_L}{\partial T}& \frac{\partial \nu_R}{\partial T}
\end{vmatrix},
\end{align} 
so, we have
\begin{align} \nonumber
&\nu_L\left(\varepsilon-\frac{V}{2}, T+\frac{\Delta T}{2}\right)\nu_R\left(\varepsilon+\frac{V}{2},T-\frac{\Delta T}{2}\right)\simeq &\\
&\nu_L(\varepsilon)\nu_R(\varepsilon)+\frac{V}{2}W_{\varepsilon}[\nu_L,\nu_R]-\frac{\Delta T}{2}W_T[\nu_L,\nu_R].&
\end{align}
As is evident from this expression, the noise acquires additional contributions when DOS of the systems are not proportional to each other. This mismatch between spectral densities arises, for instance, when they have different scaling dimensions, as we discuss in more detail below. Moreover, these terms are linear in biases, so they are dominant contributions to the excess noises over the equilibrium values comparing to quadratic terms of Eq. (\ref{Fcoeff}) within the symmetrized picture.

Let us decompose the total noise into the equilibrium contribution (Johnson-Nyquist noise, $S^{JN}_l=2T\mathcal{L}_l$) taken at the reference temperature $T$ (average between temperatures of two leads) and linear-in-bias terms. Higher-order terms ($\sim V^2, \sim (\Delta T)^2$) are neglected. The excess noises are
\begin{align}
\Delta S_l=S_l-S_l^{JN},
\end{align}
index $l=0,1,2$ denotes corresponding types of noise in Eq. (\ref{Slexpr}). In addition to three types of equilibrium noises (charge, mixed, heat), there are six types of bias noise (in the lowest order of bias).
From now on, we refer to the excess noise induced by voltage bias as shot noise. Three kinds of the shot noise are given by
\begin{align} \nonumber
\Delta S_l^V=&-\frac{l VG_C}{2}\left(1-\delta_{l,0}\right)\int d\varepsilon \varepsilon^{l-1}\nu_L(\varepsilon)\nu_R(\varepsilon)F(\varepsilon,0)&\\
\label{Ssn} &+\frac{VG_C}{2}\int d\varepsilon \varepsilon^lW_{\varepsilon}[\nu_L,\nu_R]F(\varepsilon,0).&
\end{align}
$\delta_{l,0}$ is the Kronecker symbol. The first term there (which is present for $l \geq 1$) is expressed through the transport coefficients $\mathcal{L}_{l-1}$ and therefore is proportional to the equilibrium components $S^{JN}_{l-1}$, while the second term takes the form
\begin{align} \label{Nl}
    \mathcal{W}^{V}_l=\frac{G_C}{4}\int d \varepsilon \frac{\varepsilon^l}{\cosh^2\left(\frac{\varepsilon}{2T}\right)}W_{\varepsilon}\left[\nu_L(\varepsilon),\nu_R(\varepsilon)\right].
\end{align}
Combining these two contributions, we obtain for the shot noise
\begin{align} \label{ExcessNoise}
    \Delta S_l^V=V\left(\mathcal{W}_l^V-l\, T\mathcal{L}_{l-1}\right).
\end{align}
This expression is \textit{local} in time. The non-local terms may appear in the symmetrized-setup noise starting only from the $\sim V^2$-terms (due to the $F^{\,\prime}(\varepsilon,0)$ term).\\ 
We follow the same procedure for the noise induced by the thermal bias, which we refer to as delta-T noise below.
After subtracting the Johnson-Nyquist component, the delta-$T$ noise reads
\begin{align} \label{SdT}
\Delta S_l^{\Delta T}=-\frac{\Delta TG_C}{2}\int d\varepsilon \varepsilon^lW_T[\nu_L,\nu_R]F(\varepsilon,0)=-\Delta T\,\mathcal{W}^T_l,
\end{align}
here we define
\begin{align} \label{WT}
    \mathcal{W}^T_l=\frac{G_C}{4}\int d\varepsilon\frac{\varepsilon^l}{\cosh^2\left(\frac{\varepsilon}{2T}\right)}W_T[\nu_L(\varepsilon),\nu_R(\varepsilon)].
\end{align}
In Appendix \ref{sec:appB}, we provide these expressions explicitly in the time domain. \\
The symmetrized frame of reference is convenient for calculations. However, this symmetry between two systems is usually broken in experiments, where one of the systems is kept at fixed temperature (by connecting it to a thermostat) and chemical potential (through applied gate voltages) which are used as reference values, and the biases are applied to the other system. The translation between two frameworks is shown in Appendix \ref{sec:appB}, where the limiting case of a FL-NFL junction reproduces noise relations derived in \cite{Pavlov2025a, Pavlov2026b}.
\section{Noise reciprocity in an nFL-nFL junction}  
\label{sec:reciprocity}
In this section, we derive noise reciprocity relations that generalize the results of \cite{Pavlov2025a} to the case of the non-Fermi liquids. To establish a connection between shot and delta-T noise, one needs to find a relation between the Wronskians (\ref{WrV}). This connection is straightforward when one of the systems in the setup is a FL, where biases can be shifted to the FL lead, whose DOS does not depend on the biases. The situation becomes more complicated for setups of two nFLs. In the most general case, there are no reciprocity relations between the noise coefficients (similarly, the reciprocity between off-diagonal transport coefficients for currents may be broken under some conditions \cite{Benenti2017}). However, the form of conformal correlators Eq. (\ref{GFconf}) imposes sufficiently strict conditions on voltage and temperature derivatives that they can be related to each other without further assumptions. DOS of such systems have the property
\begin{align}
T\partial_T\nu_{j}(\varepsilon)=(\alpha-1)\nu_j(\varepsilon)-\varepsilon\partial_{\varepsilon}\nu_j(\varepsilon), \,\, j=\{L,R\},
\end{align}
which is obtained by combining Eqs. (\ref{DoSt}) and (\ref{GFconf}). 
The real time representation of this identity is Eq. (\ref{TVrelation_t}).  Plugging it into the Wronskian integral Eq. (\ref{WT}) for two systems with scaling dimensions $\alpha$ and $\beta$, we obtain
\begin{align}
T W_T\left[\nu_L, \nu_R\right]=(\beta-\alpha)\nu_L\nu_R-\varepsilon W_{\varepsilon}\left[\nu_L, \nu_R\right].
\end{align}
This relation, along with Eqs. (\ref{Nl}) and (\ref{WT}), produce
\begin{align} \label{Wreciprocity}
\mathcal{W}_{l+1}^V+T\mathcal{W}_l^T=(\beta-\alpha)T\mathcal{L}_l.
\end{align}
With the definitions (\ref{ExcessNoise}), (\ref{SdT}), and the equilibrium noise $\mathcal{L}_l=\frac{S_l^{JN}}{2T}$, we have two reciprocity relations for linear-response noises between two conformal systems
\begin{align}
&\frac{\partial \Delta S_{m}^V}{\partial V}=T \frac{\partial \Delta S_c^{\Delta T}}{\partial (\Delta T)}+\frac{\beta-\alpha-1}{2}S_c^{JN},&\\
&\frac{\partial \Delta S_{h}^V}{\partial V}=T \frac{\partial \Delta S_m^{\Delta T}}{\partial (\Delta T)}+\frac{\beta-\alpha-2}{2}S_m^{JN}.&
\end{align}
These reciprocity relations are written for the symmetrized setup. Depending on the system under consideration, they can be shifted to an appropriate reference frame. This procedure is demonstrated in Appendix \ref{sec:AppC}.
\section{Universal relations for noise}
\label{sec:universalR}
With the results of previous sections, we can extend the nFL-nFL universality discussed in Section \ref{sec:currents} to noises. Using Wronskian expressions (\ref{Nexpr}), (\ref{WTsym}) and the conformal scaling particle-hole symmetric ansatz (\ref{ConfAns}), we can calculate noise components for two nFLs explicitly. In particular, we have
\begin{align} \label{W1Vun}
\mathcal{W}_1^V=\frac{\beta-\alpha}{\alpha+\beta}T\mathcal{L}_0,
\end{align}
\begin{align} \label{W0Tun}
\mathcal{W}_0^T=\frac{(\beta-\alpha)(\alpha+\beta-1)}{\alpha+\beta}\mathcal{L}_0,
\end{align}
\begin{align} \label{W2Tun}
\mathcal{W}_2^T=(\pi T)^2\frac{\alpha\beta(\beta-\alpha)(\alpha+\beta-2)}{(\alpha+\beta)(\alpha+\beta+2)}\mathcal{L}_0,
\end{align}
The other three Wronskians vanish due to the chosen particle-hole symmetric ansatz. In principle, spectral asymmetry effects can be directly incorporated into the picture as was done in \cite{Pavlov2025a} to obtain the universal relations between the odd transport coefficients (thermoelectric coefficient, charge shot noise, heat shot noise). Additionally, note that the three remaining Wronskians are not independent, (\ref{W1Vun}) and (\ref{W0Tun}) satisfy the relation (\ref{Wreciprocity}). The noise decompositions through the Wronskians (\ref{ExcessNoise}), (\ref{SdT}), allow us to write the noise counterparts of the Wiedemann-Franz law, finding universal ratios between noise components and charge conductance in the symmetrized setup. Let us denote $\delta S_m^V\equiv \frac{\partial \Delta S_m^V}{\partial V}$, $\delta S_c^T\equiv \frac{\partial \Delta S_c^T}{\partial (\Delta T)}$, $\delta S_h^T\equiv \frac{\partial \Delta S_h^T}{\partial (\Delta T)}$, 
\begin{align} \label{SmV}
    \frac{\delta S_m^V}{T\mathcal{L}_0}=-\frac{2\alpha}{\alpha+\beta},
\end{align}
\begin{align} \label{ScT}
    \frac{\delta S_c^T}{\mathcal{L}_0}=\frac{(\alpha-\beta)(\alpha+\beta-1)}{\alpha+\beta},
\end{align}
\begin{align} \label{ShT}
    \frac{\delta S_h^T}{T^2\mathcal{L}_0}=\pi^2\frac{\alpha\beta(\alpha-\beta)(\alpha+\beta-2)}{(\alpha+\beta)(\alpha+\beta+2)}.
\end{align}
In Appendix \ref{sec:AppC}, we show how there ratios are transformed when one considers a non-symmetric setup with respect to biases (the reference temperature is $T=T_L$, and the reference chemical potential is $\mu_L=0$). In this case, the limit of a FL contact $\beta=1$ reproduces the universal noise relations for an STM probe reported in \cite{Pavlov2025a}.
\begin{figure}[t!]
\vspace{-0.4cm}
\center
\hspace*{-1.5cm}
\includegraphics[width=1.2\linewidth]{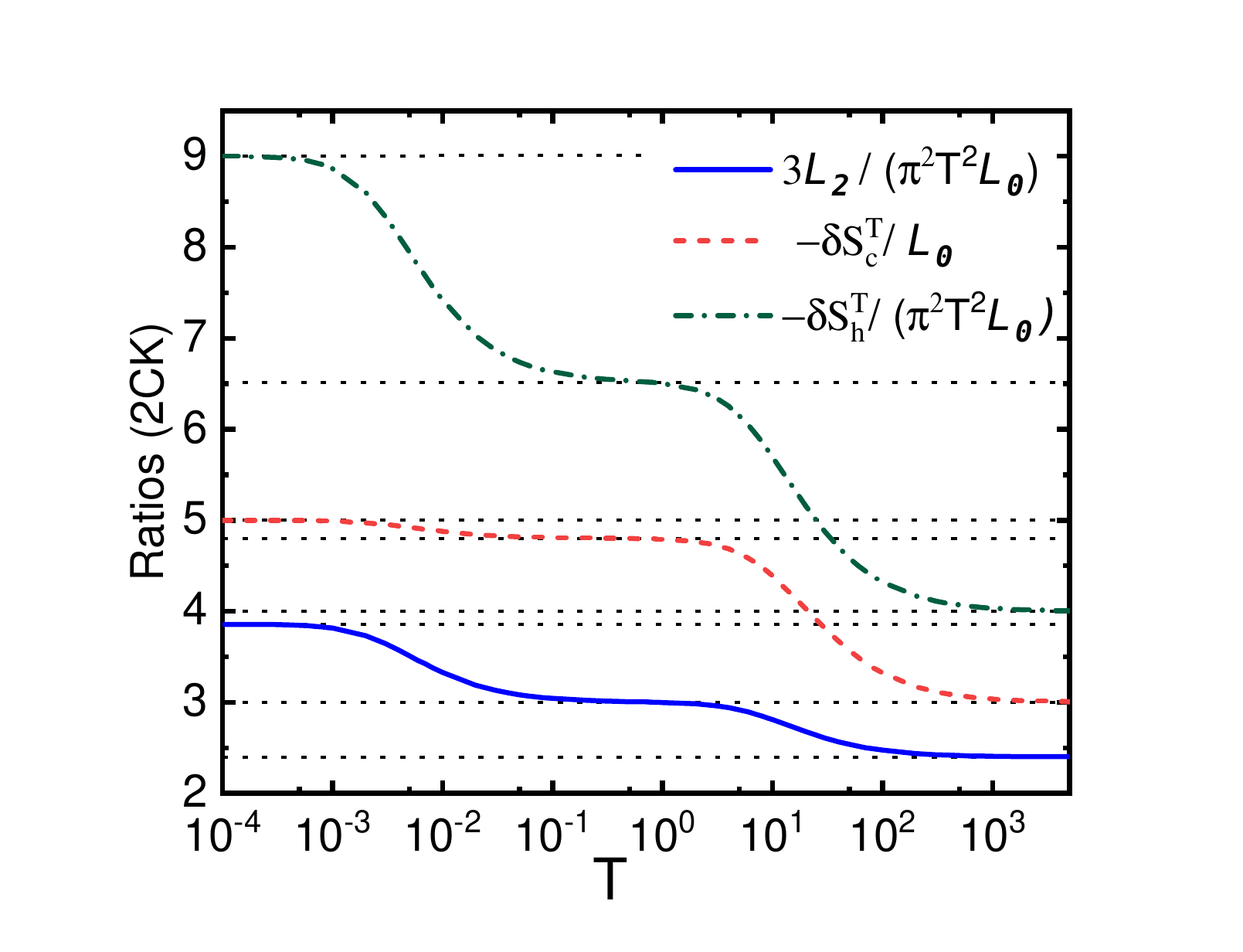} 
\vspace{-1cm}
\caption{Ratios between symmetric transport and noise integrals for a 2CK-2CK system (\ref{2CK_DOS}). We apply the bias and measure the noise in the right system, the left systems' chemical potential and temperature are fixed. $\Gamma_L=0.02$, $\Gamma_R=50$ in arbitrary energy units. Horizontal dotted lines indicate the asymptotic limits Eqs. (\ref{RL}), (\ref{ScTb}), (\ref{ShTb}). Horizontal axis (temperature) is in a log-scale.}
\label{fig:ratios2CK} \vspace{-0.0cm}
\end{figure}

To illustrate the emergent universality, let us consider a device comprised of two two-channel charge Kondo (2CK) circuits connected through a weak tunnel junction. For this illustration, we shift from the symmetrized setup, choose one of the system as a probe, e.g., the right one, which is used to investigate the other system, and set temperature and chemical potential of the left system as reference values with respect to biases. This situation, detailed in Appendix \ref{sec:AppC}, is more relevant for experimental tests than the symmetrized protocol. The particle-hole-even part of the DOS in each system is known exactly \cite{Nguyen2026, KiselevUn2},
\begin{align} \label{2CK_DOS}
    \nu_j^e(\varepsilon)\sim\int dx\frac{\cosh\left(\frac{\varepsilon}{2T}\right)}{\cosh\frac{x}{2}}\frac{\Gamma_j}{x^2+(\Gamma_j/T)^2}\frac{x+\varepsilon/T}{\sinh\left(\frac{x+\varepsilon/T}{2}\right)}.
\end{align}
Parameter $\Gamma_j$ ($j=L,R$) is the width of the Kondo resonance peak which brings an additional energy scale to the problem. At temperatures far exceeding this width $T\gg\Gamma_j$, the system is in the two-channel regime and its DOS is asymptotically described by Eq. (\ref{GFconf}) with $\alpha=2$. In the low temperature limit $T\ll\Gamma_j$, one of the channels effectively decouples and the system crosses over into a single-channel charge Kondo (1CK) regime, in which its DOS is asymptotically given by Eq. (\ref{GFconf}) with $\alpha=3$. The detailed analysis of noises in charge Kondo devices is given in \cite{KiselevUn2}. For the purpose of this illustration, we consider only the spectral-symmetric part of the DOS, though this analysis can be immediately extended to the linear-response current and noise components that are proportional to the spectral asymmetry parameter (odd components in terminology of \cite{Pavlov2025a}). In the following, we neglect the signs of the ratios connecting components that depend on different biases, as these signs can be reversed by reversing one of the biases. Let us choose Kondo resonance widths obeying $\Gamma_L\ll \Gamma_R$. In this case, the 2CK-2CK device exhibits several asymptotic regimes connected by crossovers: i) $T\gg \text{max}\{\Gamma_L,\, \Gamma_R\}$, both systems are in the 2CK regime, $\alpha=\beta=2$, so their symmetric current and noise components are related as $R_L=2.4$, $\frac{\delta S_c^T}{\mathcal{L_0}}=3$, $\frac{\delta S_h^T}{\pi^2 T^2 \mathcal{L}_0}=4$; ii) $\Gamma_L\ll T\ll \Gamma_R$, the left system is still in the 2CK regime, while the right one has already transitioned into the 1CK regime, so the devices operates as a 2CK-1CK junction, $\alpha=2$, $\beta=3$, which gives $R_L=3$, $\frac{\delta S_c^T}{\mathcal{L_0}}=\frac{24}{5}$, $\frac{\delta S_h^T}{\pi^2 T^2 \mathcal{L}_0}=\frac{228}{35}$, note that unlike the Lorenz ratio for currents, the noise ratios would be different for the 1CK-2CK case (namely, if the probe is in the 2CK regime and the system is 1CK); iii) $T\ll \text{min}\{\Gamma_L,\Gamma_R\}$, we have both systems are in the 1CK regime, so we have a 1CK-1CK junction with $R_L=\frac{27}{7}$, $\frac{\delta S_c^T}{\mathcal{L_0}}=5$, $\frac{\delta S_h^T}{\pi^2 T^2 \mathcal{L}_0}=9$. Fig. \ref{fig:ratios2CK} shows that two systems with DOS (\ref{2CK_DOS}) indeed realize these asymptotic regimes that are connected by smooth crossovers. All the ratios become non-universal in the intermediate regimes where several energy scales compete.
\section{Noise magnification by an nFL probe}
\label{sec:magnification}
In this section, we discuss how an nFL system can serve as a ``noise microscope'', namely, an nFL system can boost the noise of the investigated system comparing to a FL probe. For this purpose, we focus on the charge current and charge delta-T noise, though this discussion applies to other components of currents and noises as well. First, we consider the symmetrized setup of Section \ref{sec:noise}. As is evident from Eq. (\ref{SdT}), the linear component of the delta-T noises vanishes in the symmetrized frame of reference as long as two systems connected by the junction have proportional (even components of) DOS, $\nu_L(\varepsilon)\sim const* \nu_R(\varepsilon)$, due to the Wronskian properties. To increase the noise components Eqs. (\ref{W1Vun})-(\ref{W2Tun}), the difference $|\beta-\alpha |$ should be maximized. Conversely, the suppression of the weak bias noise is a signature that the probe and the investigated system have matching DOS. 
Note, however, that moving out of the symmetrized frame of reference, additional contributions proportional to linear-response transport coefficients appear in delta-T noises (and are always present for shot-noise) as is shown in Appendix \ref{sec:AppC}. The same applies to shot noises and mixed noises, with an exception of charge shot noise (Eq. (\ref{modSV})). These additional components can counterbalance the apparent boost of noise, however, the charge shot noise contribution always benefits from larger mismatch of scaling dimensions of two systems.

Holding the temperature and chemical potential of one of the systems fixed, we see that all discussed even universal ratios (including the Lorenz ratio) are monotonic functions of the scaling exponents of both systems. It means that a device with pairwise larger scaling dimensions is always more efficient in conducting heat comparing to conducting charge, and the noises are boosted with respect to the currents. These universal ratio boosts are shown in Fig. {\ref{fig:ratios_conf} for fixed exponents $\beta$ of the probe. A further observation follows from Eq. (\ref{reciprC}) - the reciprocity relations establish that the difference between shot noise and corresponding delta-T components is the equilibrium noise with a prefactor that depends solely on the scaling exponent of the probe.
\begin{figure}[t!]
\vspace{-0.4cm}
\center
\hspace*{-1.5cm}
\includegraphics[width=1.2\linewidth]{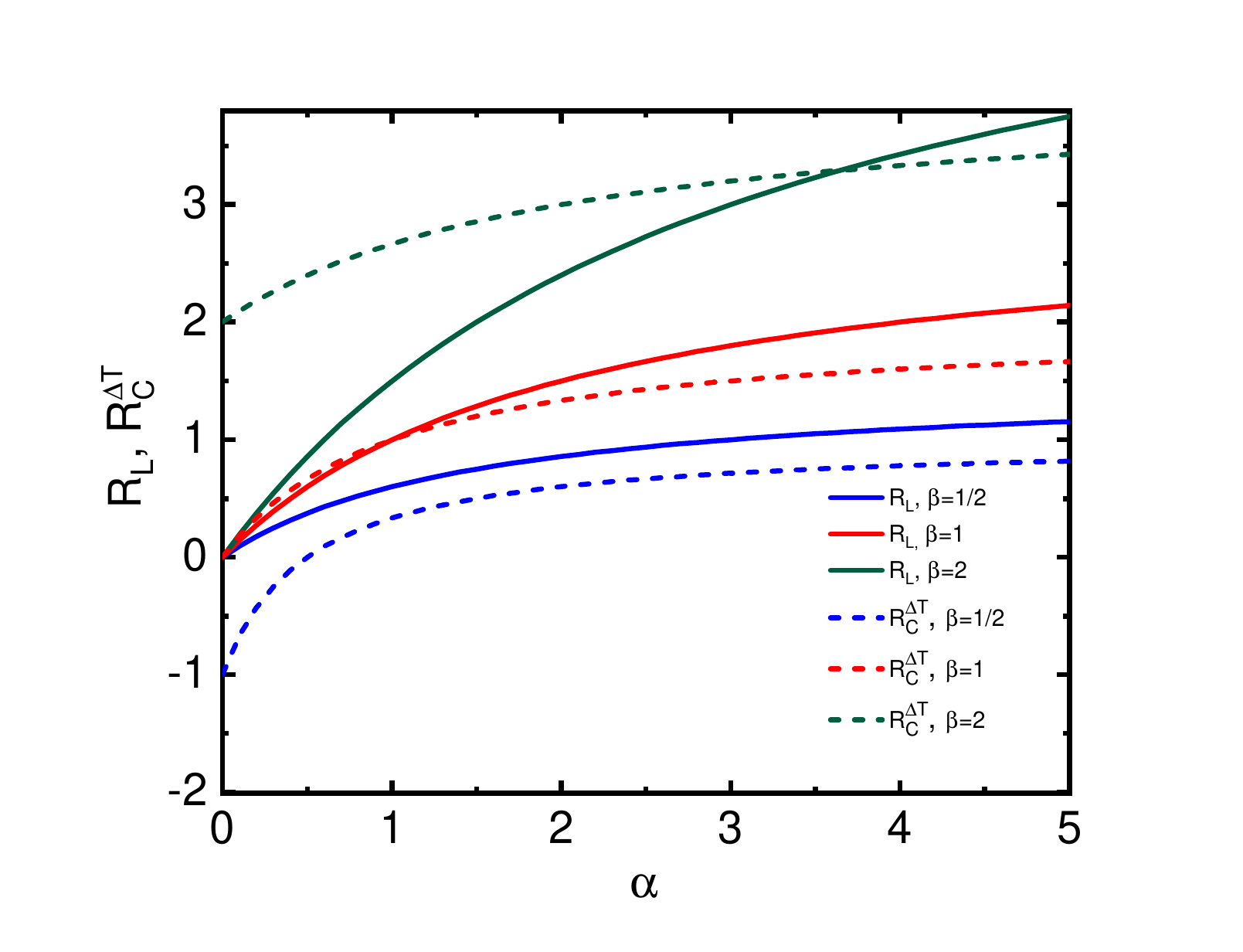} 
\vspace{-1cm}
\caption{Lorenz ratio $R_L$ and the ratio $R_C^{\Delta T}=\frac{\delta S_c^{\Delta T}}{\mathcal{L}_0}$ at fixed probe exponents $\beta=\{\frac{1}{2},1,2\}$ versus the scaling exponent of the probed system.}
\label{fig:ratios_conf} \vspace{-0.0cm}
\end{figure}

An interesting property of charge delta-T noise is that it vanishes in symmetric (\ref{ScT}) and non-symmetric (\ref{ScTb}) frames at the same time for $\alpha=\beta=\frac{1}{2}$. Such a scaling exponent is not commonly realized in experimental systems, however, it is the case for two SYK dots in conformal regimes connected through a tunnel junction \cite{Khveshchenko2020}.

The absolute values of the transport coefficient scale at low temperature as $\mathcal{L}_0\sim T^{\alpha+\beta-2}$, Eq. (\ref{L0conf}), and the other current and noise coefficients scale accordingly (with exponents containing $\alpha+\beta$). Therefore, larger $\beta$ of the probe is beneficial for the overall signal boost at high temperatures comparing to the FL probe. In contrast, the low-temperature transport signals would benefit from making $\beta<1$, as the resulting low-energy DOS increase acts as a magnifying glass for the probed system. Beyond proposed SYK realizations \cite{Chen2018, Gnezdilov2018, Can2019, Kruchkov2019, Pavlov2020, Anderson2024}, which would achieve $\beta=\frac{1}{2}$, the increased low-energy DOS (playing the role of $\beta<1$) is typical for systems with van Hove singularities \cite{Efremov2019, Chandrasekaran2020, Yuan2020,Zervou2023}.
As a further qualitative distinction from the currents, the noise in the device depends on where the measurement is taken. E.g., the 1CK-2CK and 2CK-1CK devices (the probe is taken in the second system) have different noise behavior and different values of the universal ratios, which is due to the intrinsic asymmetry of the voltage in Eq. (\ref{Slexpr}) even in the symmetrized setup. In these ways, an nFL probe whose properties are known and can be controlled (e. g., by applied gate voltage) can be coupled through an STM-like tunnel junction to an unknown system of interest to obtain more nuanced information about this system comparing to the metallic (FL) tip.
\section{Conclusions}
\label{sec:conclusions}
In this work we developed a linear-response theory for noise in a transport setup of two arbitrary systems weakly coupled through a tunnel junction. As usual for the tunnel junction devices, the properties of the currents and noises are determined by the transmission coefficient of the system. However, the transmission coefficient is typically assumed to be independent of the applied voltage or temperature bias (or this dependence can be gauged away). This assumption is satisfied when at least one of the systems in the device is a Fermi liquid with constant DOS. A paradigmatic example of such a case is an STM setup, where a metallic tip is used to probe properties of an unknown (potentially, non-Fermi liquid) system. The situation becomes drastically different when the junction involves two non-Fermi liquids, where this earlier reasoning fails. Our results establish general forms of weak-tunneling zero-frequency noise without any assumptions on the transmission coefficient structure. Unlike the linear response theory for currents, the choice of the reference frame (what is the reference temperature and chemical potential of the device and how the biases are applied) affects the results for noise. We established the reference frame transformations that allow switching between different pictures, since symmetric setups are usually more convenient for theoretical analysis, while the experiments usually deal with asymmetric frameworks.

Our results establish conditions for noise reciprocity relations, originally reported for a FL probe in \cite{Pavlov2025a}, to hold in a general case. With an additional assumption that two-point correlators of both systems obey conformal scaling, we derive universal noise relations generalizing the Wiedemann-Franz law to the noise components between two non-Fermi-liquids. It is worth mentioning that while the exact ratios derived here rely on conformal symmetry, which causes these ratios to be rational functions of the scaling exponents, the general idea for the noise universality holds beyond it as far as correlators of both systems behave as  single-scaling functions of energy and temperature. This point is illustrated in Section \ref{sec:universalR} for a 2CK-2CK device, where both regimes of the universality and regimes breaking the universality are clearly seen. Overall, the applicability of the derived noise relations is as broad (conversely, as restricted) as the applicability of the generalized Wiedemann-Franz law.

These results offer intriguing possibilities to utilize non-Fermi liquids as probing tools to other non-Fermi liquids. E. g., by extending the STM setup to an NFL tip probing another system, one can design this tip to act as a ``noise microscope'' which enhances the features of the investigated system over a certain temperature range.
\section*{Acknowledgments}
We thank Liliana Arrachea, Francesco Buccheri, Yuval Gefen, Igor Gornyi, Jukka Pekola, and Gu Zhang for stimulating discussions. We acknowledge the use of GPT-6.3 Astra for crosschecking derived formulas and proofreading the manuscript.
Research of M.N.K. was supported in part by grant NSF PHY-2309135 to the Kavli Institute for Theoretical Physics (KITP) and in part at the Aspen Center for Physics, which is supported by a grant from the Simons Foundation (1161654, Troyer).  

\bibliography{refNoise}

\begin{thebibliography}{72}%
\makeatletter
\providecommand \@ifxundefined [1]{%
 \@ifx{#1\undefined}
}%
\providecommand \@ifnum [1]{%
 \ifnum #1\expandafter \@firstoftwo
 \else \expandafter \@secondoftwo
 \fi
}%
\providecommand \@ifx [1]{%
 \ifx #1\expandafter \@firstoftwo
 \else \expandafter \@secondoftwo
 \fi
}%
\providecommand \natexlab [1]{#1}%
\providecommand \enquote  [1]{``#1''}%
\providecommand \bibnamefont  [1]{#1}%
\providecommand \bibfnamefont [1]{#1}%
\providecommand \citenamefont [1]{#1}%
\providecommand \href@noop [0]{\@secondoftwo}%
\providecommand \href [0]{\begingroup \@sanitize@url \@href}%
\providecommand \@href[1]{\@@startlink{#1}\@@href}%
\providecommand \@@href[1]{\endgroup#1\@@endlink}%
\providecommand \@sanitize@url [0]{\catcode `\\12\catcode `\$12\catcode
  `\&12\catcode `\#12\catcode `\^12\catcode `\_12\catcode `\%12\relax}%
\providecommand \@@startlink[1]{}%
\providecommand \@@endlink[0]{}%
\providecommand \url  [0]{\begingroup\@sanitize@url \@url }%
\providecommand \@url [1]{\endgroup\@href {#1}{\urlprefix }}%
\providecommand \urlprefix  [0]{URL }%
\providecommand \Eprint [0]{\href }%
\providecommand \doibase [0]{https://doi.org/}%
\providecommand \selectlanguage [0]{\@gobble}%
\providecommand \bibinfo  [0]{\@secondoftwo}%
\providecommand \bibfield  [0]{\@secondoftwo}%
\providecommand \translation [1]{[#1]}%
\providecommand \BibitemOpen [0]{}%
\providecommand \bibitemStop [0]{}%
\providecommand \bibitemNoStop [0]{.\EOS\space}%
\providecommand \EOS [0]{\spacefactor3000\relax}%
\providecommand \BibitemShut  [1]{\csname bibitem#1\endcsname}%
\let\auto@bib@innerbib\@empty
\bibitem [{\citenamefont {Goldhaber-Gordon}\ \emph
  {et~al.}(1998{\natexlab{a}})\citenamefont {Goldhaber-Gordon}, \citenamefont
  {Shtrikman}, \citenamefont {Mahalu}, \citenamefont {Abusch-Magder},
  \citenamefont {Meirav},\ and\ \citenamefont {Kastner}}]{GoldhaberGordon1998}%
  \BibitemOpen
  \bibfield  {author} {\bibinfo {author} {\bibfnamefont {D.}~\bibnamefont
  {Goldhaber-Gordon}}, \bibinfo {author} {\bibfnamefont {H.}~\bibnamefont
  {Shtrikman}}, \bibinfo {author} {\bibfnamefont {D.}~\bibnamefont {Mahalu}},
  \bibinfo {author} {\bibfnamefont {D.}~\bibnamefont {Abusch-Magder}}, \bibinfo
  {author} {\bibfnamefont {U.}~\bibnamefont {Meirav}},\ and\ \bibinfo {author}
  {\bibfnamefont {M.~A.}\ \bibnamefont {Kastner}},\ }\bibfield  {title}
  {\bibinfo {title} {Kondo effect in a single-electron transistor},\ }\href
  {https://doi.org/10.1038/34373} {\bibfield  {journal} {\bibinfo  {journal}
  {Nature}\ }\textbf {\bibinfo {volume} {391}},\ \bibinfo {pages} {156}
  (\bibinfo {year} {1998}{\natexlab{a}})}\BibitemShut {NoStop}%
\bibitem [{\citenamefont {Goldhaber-Gordon}\ \emph
  {et~al.}(1998{\natexlab{b}})\citenamefont {Goldhaber-Gordon}, \citenamefont
  {G\"ores}, \citenamefont {Kastner}, \citenamefont {Shtrikman}, \citenamefont
  {Mahalu},\ and\ \citenamefont {Meirav}}]{GoldhaberGordon1998b}%
  \BibitemOpen
  \bibfield  {author} {\bibinfo {author} {\bibfnamefont {D.}~\bibnamefont
  {Goldhaber-Gordon}}, \bibinfo {author} {\bibfnamefont {J.}~\bibnamefont
  {G\"ores}}, \bibinfo {author} {\bibfnamefont {M.~A.}\ \bibnamefont
  {Kastner}}, \bibinfo {author} {\bibfnamefont {H.}~\bibnamefont {Shtrikman}},
  \bibinfo {author} {\bibfnamefont {D.}~\bibnamefont {Mahalu}},\ and\ \bibinfo
  {author} {\bibfnamefont {U.}~\bibnamefont {Meirav}},\ }\bibfield  {title}
  {\bibinfo {title} {From the {K}ondo regime to the mixed-valence regime in a
  single-electron transistor},\ }\href
  {https://doi.org/10.1103/PhysRevLett.81.5225} {\bibfield  {journal} {\bibinfo
   {journal} {Phys. Rev. Lett.}\ }\textbf {\bibinfo {volume} {81}},\ \bibinfo
  {pages} {5225} (\bibinfo {year} {1998}{\natexlab{b}})}\BibitemShut {NoStop}%
\bibitem [{\citenamefont {Godijn}\ \emph {et~al.}(1999)\citenamefont {Godijn},
  \citenamefont {M\"oller}, \citenamefont {Buhmann}, \citenamefont
  {Molenkamp},\ and\ \citenamefont {van Langen}}]{Godijin1999}%
  \BibitemOpen
  \bibfield  {author} {\bibinfo {author} {\bibfnamefont {S.~F.}\ \bibnamefont
  {Godijn}}, \bibinfo {author} {\bibfnamefont {S.}~\bibnamefont {M\"oller}},
  \bibinfo {author} {\bibfnamefont {H.}~\bibnamefont {Buhmann}}, \bibinfo
  {author} {\bibfnamefont {L.~W.}\ \bibnamefont {Molenkamp}},\ and\ \bibinfo
  {author} {\bibfnamefont {S.~A.}\ \bibnamefont {van Langen}},\ }\bibfield
  {title} {\bibinfo {title} {Thermopower of a chaotic quantum dot},\ }\href
  {https://doi.org/10.1103/PhysRevLett.82.2927} {\bibfield  {journal} {\bibinfo
   {journal} {Phys. Rev. Lett.}\ }\textbf {\bibinfo {volume} {82}},\ \bibinfo
  {pages} {2927} (\bibinfo {year} {1999})}\BibitemShut {NoStop}%
\bibitem [{\citenamefont {Perrin}\ \emph {et~al.}(2013)\citenamefont {Perrin},
  \citenamefont {Verzijl}, \citenamefont {Martin}, \citenamefont {Shaikh},
  \citenamefont {Eelkema}, \citenamefont {van Esch}, \citenamefont {van
  Ruitenbeek}, \citenamefont {Thijssen}, \citenamefont {van~der Zant},\ and\
  \citenamefont {Duli\'c}}]{Perrin2013}%
  \BibitemOpen
  \bibfield  {author} {\bibinfo {author} {\bibfnamefont {M.~L.}\ \bibnamefont
  {Perrin}}, \bibinfo {author} {\bibfnamefont {C.~J.~O.}\ \bibnamefont
  {Verzijl}}, \bibinfo {author} {\bibfnamefont {C.~A.}\ \bibnamefont {Martin}},
  \bibinfo {author} {\bibfnamefont {A.~J.}\ \bibnamefont {Shaikh}}, \bibinfo
  {author} {\bibfnamefont {R.}~\bibnamefont {Eelkema}}, \bibinfo {author}
  {\bibfnamefont {J.~H.}\ \bibnamefont {van Esch}}, \bibinfo {author}
  {\bibfnamefont {J.~M.}\ \bibnamefont {van Ruitenbeek}}, \bibinfo {author}
  {\bibfnamefont {J.~M.}\ \bibnamefont {Thijssen}}, \bibinfo {author}
  {\bibfnamefont {H.~S.~J.}\ \bibnamefont {van~der Zant}},\ and\ \bibinfo
  {author} {\bibfnamefont {D.}~\bibnamefont {Duli\'c}},\ }\bibfield  {title}
  {\bibinfo {title} {Large tunable image-charge effects in single-molecule
  junctions},\ }\href {https://doi.org/10.1038/nnano.2013.26} {\bibfield
  {journal} {\bibinfo  {journal} {Nature Nanotech.}\ }\textbf {\bibinfo
  {volume} {8}},\ \bibinfo {pages} {282} (\bibinfo {year} {2013})}\BibitemShut
  {NoStop}%
\bibitem [{\citenamefont {Dani}\ \emph {et~al.}(2022)\citenamefont {Dani},
  \citenamefont {Hussein}, \citenamefont {Bayer}, \citenamefont {Kohler},\ and\
  \citenamefont {Haug}}]{Dani2022}%
  \BibitemOpen
  \bibfield  {author} {\bibinfo {author} {\bibfnamefont {O.}~\bibnamefont
  {Dani}}, \bibinfo {author} {\bibfnamefont {R.}~\bibnamefont {Hussein}},
  \bibinfo {author} {\bibfnamefont {J.~C.}\ \bibnamefont {Bayer}}, \bibinfo
  {author} {\bibfnamefont {S.}~\bibnamefont {Kohler}},\ and\ \bibinfo {author}
  {\bibfnamefont {R.~J.}\ \bibnamefont {Haug}},\ }\bibfield  {title} {\bibinfo
  {title} {Temperature-dependent broadening of coherent current peaks in {InAs}
  double quantum dots},\ }\href {https://doi.org/10.1038/s42005-022-01074-z}
  {\bibfield  {journal} {\bibinfo  {journal} {Commun. Phys.}\ }\textbf
  {\bibinfo {volume} {5}},\ \bibinfo {pages} {292} (\bibinfo {year}
  {2022})}\BibitemShut {NoStop}%
\bibitem [{\citenamefont {Scheibner}\ \emph {et~al.}(2005)\citenamefont
  {Scheibner}, \citenamefont {Buhmann}, \citenamefont {Reuter}, \citenamefont
  {Kiselev},\ and\ \citenamefont {Molenkamp}}]{Scheibner2005}%
  \BibitemOpen
  \bibfield  {author} {\bibinfo {author} {\bibfnamefont {R.}~\bibnamefont
  {Scheibner}}, \bibinfo {author} {\bibfnamefont {H.}~\bibnamefont {Buhmann}},
  \bibinfo {author} {\bibfnamefont {D.}~\bibnamefont {Reuter}}, \bibinfo
  {author} {\bibfnamefont {M.~N.}\ \bibnamefont {Kiselev}},\ and\ \bibinfo
  {author} {\bibfnamefont {L.~W.}\ \bibnamefont {Molenkamp}},\ }\bibfield
  {title} {\bibinfo {title} {Thermopower of a {K}ondo spin-correlated quantum
  dot},\ }\href {https://doi.org/10.1103/PhysRevLett.95.176602} {\bibfield
  {journal} {\bibinfo  {journal} {Phys. Rev. Lett.}\ }\textbf {\bibinfo
  {volume} {95}},\ \bibinfo {pages} {176602} (\bibinfo {year}
  {2005})}\BibitemShut {NoStop}%
\bibitem [{\citenamefont {Iftikhar}\ \emph {et~al.}(2015)\citenamefont
  {Iftikhar}, \citenamefont {Jezouin}, \citenamefont {Anthore}, \citenamefont
  {Gennser}, \citenamefont {Parmentier}, \citenamefont {Cavanna},\ and\
  \citenamefont {Pierre}}]{Iftikhar2015}%
  \BibitemOpen
  \bibfield  {author} {\bibinfo {author} {\bibfnamefont {Z.}~\bibnamefont
  {Iftikhar}}, \bibinfo {author} {\bibfnamefont {S.}~\bibnamefont {Jezouin}},
  \bibinfo {author} {\bibfnamefont {A.}~\bibnamefont {Anthore}}, \bibinfo
  {author} {\bibfnamefont {U.}~\bibnamefont {Gennser}}, \bibinfo {author}
  {\bibfnamefont {F.~D.}\ \bibnamefont {Parmentier}}, \bibinfo {author}
  {\bibfnamefont {A.}~\bibnamefont {Cavanna}},\ and\ \bibinfo {author}
  {\bibfnamefont {F.}~\bibnamefont {Pierre}},\ }\bibfield  {title} {\bibinfo
  {title} {Two-channel {K}ondo effect and renormalization flow with macroscopic
  quantum charge states},\ }\href {https://doi.org/10.1038/nature15384}
  {\bibfield  {journal} {\bibinfo  {journal} {Nature}\ }\textbf {\bibinfo
  {volume} {526}},\ \bibinfo {pages} {233} (\bibinfo {year}
  {2015})}\BibitemShut {NoStop}%
\bibitem [{\citenamefont {Iftikhar}\ \emph {et~al.}(2018)\citenamefont
  {Iftikhar}, \citenamefont {Anthore}, \citenamefont {Mitchell}, \citenamefont
  {Parmentier}, \citenamefont {Gennser}, \citenamefont {Ouerghi}, \citenamefont
  {Cavanna}, \citenamefont {Mora}, \citenamefont {Simon},\ and\ \citenamefont
  {Pierre}}]{Iftikhar2018}%
  \BibitemOpen
  \bibfield  {author} {\bibinfo {author} {\bibfnamefont {Z.}~\bibnamefont
  {Iftikhar}}, \bibinfo {author} {\bibfnamefont {A.}~\bibnamefont {Anthore}},
  \bibinfo {author} {\bibfnamefont {A.~K.}\ \bibnamefont {Mitchell}}, \bibinfo
  {author} {\bibfnamefont {F.~D.}\ \bibnamefont {Parmentier}}, \bibinfo
  {author} {\bibfnamefont {U.}~\bibnamefont {Gennser}}, \bibinfo {author}
  {\bibfnamefont {A.}~\bibnamefont {Ouerghi}}, \bibinfo {author} {\bibfnamefont
  {A.}~\bibnamefont {Cavanna}}, \bibinfo {author} {\bibfnamefont
  {C.}~\bibnamefont {Mora}}, \bibinfo {author} {\bibfnamefont {P.}~\bibnamefont
  {Simon}},\ and\ \bibinfo {author} {\bibfnamefont {F.}~\bibnamefont
  {Pierre}},\ }\bibfield  {title} {\bibinfo {title} {Tunable quantum
  criticality and super-ballistic transport in a ``charge'' {K}ondo circuit},\
  }\href {https://doi.org/10.1126/science.aan5592} {\bibfield  {journal}
  {\bibinfo  {journal} {Science}\ }\textbf {\bibinfo {volume} {360}},\ \bibinfo
  {pages} {1315} (\bibinfo {year} {2018})}\BibitemShut {NoStop}%
\bibitem [{\citenamefont {Borzenets}\ \emph {et~al.}(2020)\citenamefont
  {Borzenets}, \citenamefont {Shim}, \citenamefont {Chen}, \citenamefont
  {Ludwig}, \citenamefont {Wieck}, \citenamefont {Tarucha}, \citenamefont
  {Sim},\ and\ \citenamefont {Yamamoto}}]{Borzenets2020}%
  \BibitemOpen
  \bibfield  {author} {\bibinfo {author} {\bibfnamefont {I.~V.}\ \bibnamefont
  {Borzenets}}, \bibinfo {author} {\bibfnamefont {J.}~\bibnamefont {Shim}},
  \bibinfo {author} {\bibfnamefont {J.~C.~H.}\ \bibnamefont {Chen}}, \bibinfo
  {author} {\bibfnamefont {A.}~\bibnamefont {Ludwig}}, \bibinfo {author}
  {\bibfnamefont {A.~D.}\ \bibnamefont {Wieck}}, \bibinfo {author}
  {\bibfnamefont {S.}~\bibnamefont {Tarucha}}, \bibinfo {author} {\bibfnamefont
  {H.-S.}\ \bibnamefont {Sim}},\ and\ \bibinfo {author} {\bibfnamefont
  {M.}~\bibnamefont {Yamamoto}},\ }\bibfield  {title} {\bibinfo {title}
  {Observation of the {K}ondo screening cloud},\ }\href
  {https://doi.org/10.1038/s41586-020-2058-6} {\bibfield  {journal} {\bibinfo
  {journal} {Nature}\ }\textbf {\bibinfo {volume} {579}},\ \bibinfo {pages}
  {210} (\bibinfo {year} {2020})}\BibitemShut {NoStop}%
\bibitem [{\citenamefont {Piquard}\ \emph {et~al.}(2023)\citenamefont
  {Piquard}, \citenamefont {Glidic}, \citenamefont {Han}, \citenamefont
  {Aassime}, \citenamefont {Cavanna}, \citenamefont {Gennser}, \citenamefont
  {Meir}, \citenamefont {Sela}, \citenamefont {Anthore},\ and\ \citenamefont
  {Pierre}}]{Piquard2023}%
  \BibitemOpen
  \bibfield  {author} {\bibinfo {author} {\bibfnamefont {C.}~\bibnamefont
  {Piquard}}, \bibinfo {author} {\bibfnamefont {P.}~\bibnamefont {Glidic}},
  \bibinfo {author} {\bibfnamefont {C.}~\bibnamefont {Han}}, \bibinfo {author}
  {\bibfnamefont {A.}~\bibnamefont {Aassime}}, \bibinfo {author} {\bibfnamefont
  {A.}~\bibnamefont {Cavanna}}, \bibinfo {author} {\bibfnamefont
  {U.}~\bibnamefont {Gennser}}, \bibinfo {author} {\bibfnamefont
  {Y.}~\bibnamefont {Meir}}, \bibinfo {author} {\bibfnamefont {E.}~\bibnamefont
  {Sela}}, \bibinfo {author} {\bibfnamefont {A.}~\bibnamefont {Anthore}},\ and\
  \bibinfo {author} {\bibfnamefont {F.}~\bibnamefont {Pierre}},\ }\bibfield
  {title} {\bibinfo {title} {Observing the universal screening of a {K}ondo
  impurity},\ }\href {https://doi.org/10.1038/s41467-023-42857-4} {\bibfield
  {journal} {\bibinfo  {journal} {Nat. Commun.}\ }\textbf {\bibinfo {volume}
  {14}},\ \bibinfo {pages} {7263} (\bibinfo {year} {2023})}\BibitemShut
  {NoStop}%
\bibitem [{\citenamefont {Kleeorin}\ \emph {et~al.}(2019)\citenamefont
  {Kleeorin}, \citenamefont {Thierschmann}, \citenamefont {Buhmann},
  \citenamefont {Georges}, \citenamefont {Molenkamp},\ and\ \citenamefont
  {Meir}}]{Kleeorin2019}%
  \BibitemOpen
  \bibfield  {author} {\bibinfo {author} {\bibfnamefont {Y.}~\bibnamefont
  {Kleeorin}}, \bibinfo {author} {\bibfnamefont {H.}~\bibnamefont
  {Thierschmann}}, \bibinfo {author} {\bibfnamefont {H.}~\bibnamefont
  {Buhmann}}, \bibinfo {author} {\bibfnamefont {A.}~\bibnamefont {Georges}},
  \bibinfo {author} {\bibfnamefont {L.~W.}\ \bibnamefont {Molenkamp}},\ and\
  \bibinfo {author} {\bibfnamefont {Y.}~\bibnamefont {Meir}},\ }\bibfield
  {title} {\bibinfo {title} {How to measure the entropy of a mesoscopic system
  via thermoelectric transport},\ }\href
  {https://doi.org/10.1038/s41467-019-13630-3} {\bibfield  {journal} {\bibinfo
  {journal} {Nat. Commun.}\ }\textbf {\bibinfo {volume} {10}},\ \bibinfo
  {pages} {5801} (\bibinfo {year} {2019})}\BibitemShut {NoStop}%
\bibitem [{\citenamefont {Han}\ \emph {et~al.}(2022)\citenamefont {Han},
  \citenamefont {Iftikhar}, \citenamefont {Kleeorin}, \citenamefont {Anthore},
  \citenamefont {Pierre}, \citenamefont {Meir}, \citenamefont {Mitchell},\ and\
  \citenamefont {Sela}}]{Han2022}%
  \BibitemOpen
  \bibfield  {author} {\bibinfo {author} {\bibfnamefont {C.}~\bibnamefont
  {Han}}, \bibinfo {author} {\bibfnamefont {Z.}~\bibnamefont {Iftikhar}},
  \bibinfo {author} {\bibfnamefont {Y.}~\bibnamefont {Kleeorin}}, \bibinfo
  {author} {\bibfnamefont {A.}~\bibnamefont {Anthore}}, \bibinfo {author}
  {\bibfnamefont {F.}~\bibnamefont {Pierre}}, \bibinfo {author} {\bibfnamefont
  {Y.}~\bibnamefont {Meir}}, \bibinfo {author} {\bibfnamefont {A.~K.}\
  \bibnamefont {Mitchell}},\ and\ \bibinfo {author} {\bibfnamefont
  {E.}~\bibnamefont {Sela}},\ }\bibfield  {title} {\bibinfo {title} {Fractional
  entropy of multichannel {K}ondo systems from conductance-charge relations},\
  }\href {https://doi.org/10.1103/PhysRevLett.128.146803} {\bibfield  {journal}
  {\bibinfo  {journal} {Phys. Rev. Lett.}\ }\textbf {\bibinfo {volume} {128}},\
  \bibinfo {pages} {146803} (\bibinfo {year} {2022})}\BibitemShut {NoStop}%
\bibitem [{\citenamefont {van Dalum}\ \emph {et~al.}(2020)\citenamefont {van
  Dalum}, \citenamefont {Mitchell},\ and\ \citenamefont
  {Fritz}}]{vanDalum2020}%
  \BibitemOpen
  \bibfield  {author} {\bibinfo {author} {\bibfnamefont {G.~A.~R.}\
  \bibnamefont {van Dalum}}, \bibinfo {author} {\bibfnamefont {A.~K.}\
  \bibnamefont {Mitchell}},\ and\ \bibinfo {author} {\bibfnamefont
  {L.}~\bibnamefont {Fritz}},\ }\bibfield  {title} {\bibinfo {title}
  {Wiedemann-{F}ranz law in a non-{F}ermi liquid and {M}ajorana central charge:
  Thermoelectric transport in a two-channel {K}ondo system},\ }\href
  {https://doi.org/10.1103/PhysRevB.102.041111} {\bibfield  {journal} {\bibinfo
   {journal} {Phys. Rev. B}\ }\textbf {\bibinfo {volume} {102}},\ \bibinfo
  {pages} {041111} (\bibinfo {year} {2020})}\BibitemShut {NoStop}%
\bibitem [{\citenamefont {Kiselev}(2023)}]{Kiselev2023}%
  \BibitemOpen
  \bibfield  {author} {\bibinfo {author} {\bibfnamefont {M.~N.}\ \bibnamefont
  {Kiselev}},\ }\bibfield  {title} {\bibinfo {title} {Generalized
  {W}iedemann-{F}ranz law in a two-site charge {K}ondo circuit: {L}orenz ratio
  as a manifestation of the orthogonality catastrophe},\ }\href
  {https://doi.org/10.1103/PhysRevB.108.L081108} {\bibfield  {journal}
  {\bibinfo  {journal} {Phys. Rev. B}\ }\textbf {\bibinfo {volume} {108}},\
  \bibinfo {pages} {L081108} (\bibinfo {year} {2023})}\BibitemShut {NoStop}%
\bibitem [{\citenamefont {Vavilov}\ and\ \citenamefont
  {Stone}(2005)}]{Vavilov2005}%
  \BibitemOpen
  \bibfield  {author} {\bibinfo {author} {\bibfnamefont {M.~G.}\ \bibnamefont
  {Vavilov}}\ and\ \bibinfo {author} {\bibfnamefont {A.~D.}\ \bibnamefont
  {Stone}},\ }\bibfield  {title} {\bibinfo {title} {Failure of the
  {W}iedemann-{F}ranz law in mesoscopic conductors},\ }\href
  {https://doi.org/10.1103/PhysRevB.72.205107} {\bibfield  {journal} {\bibinfo
  {journal} {Phys. Rev. B}\ }\textbf {\bibinfo {volume} {72}},\ \bibinfo
  {pages} {205107} (\bibinfo {year} {2005})}\BibitemShut {NoStop}%
\bibitem [{\citenamefont {Stangier}\ \emph {et~al.}(2022)\citenamefont
  {Stangier}, \citenamefont {Berg},\ and\ \citenamefont
  {Schmalian}}]{Stangier2022}%
  \BibitemOpen
  \bibfield  {author} {\bibinfo {author} {\bibfnamefont {V.~C.}\ \bibnamefont
  {Stangier}}, \bibinfo {author} {\bibfnamefont {E.}~\bibnamefont {Berg}},\
  and\ \bibinfo {author} {\bibfnamefont {J.}~\bibnamefont {Schmalian}},\
  }\bibfield  {title} {\bibinfo {title} {Breakdown of the {W}iedemann-{F}ranz
  law at the {L}ifshitz point of strained
  {${\mathrm{Sr}}_{2}{\mathrm{RuO}}_{4}$}},\ }\href
  {https://doi.org/10.1103/PhysRevB.105.115113} {\bibfield  {journal} {\bibinfo
   {journal} {Phys. Rev. B}\ }\textbf {\bibinfo {volume} {105}},\ \bibinfo
  {pages} {115113} (\bibinfo {year} {2022})}\BibitemShut {NoStop}%
\bibitem [{\citenamefont {Barthold}\ \emph {et~al.}(2006)\citenamefont
  {Barthold}, \citenamefont {Hohls}, \citenamefont {Maire}, \citenamefont
  {Pierz},\ and\ \citenamefont {Haug}}]{Barthold2006}%
  \BibitemOpen
  \bibfield  {author} {\bibinfo {author} {\bibfnamefont {P.}~\bibnamefont
  {Barthold}}, \bibinfo {author} {\bibfnamefont {F.}~\bibnamefont {Hohls}},
  \bibinfo {author} {\bibfnamefont {N.}~\bibnamefont {Maire}}, \bibinfo
  {author} {\bibfnamefont {K.}~\bibnamefont {Pierz}},\ and\ \bibinfo {author}
  {\bibfnamefont {R.~J.}\ \bibnamefont {Haug}},\ }\bibfield  {title} {\bibinfo
  {title} {Enhanced shot noise in tunneling through a stack of coupled quantum
  dots},\ }\href {https://doi.org/10.1103/PhysRevLett.96.246804} {\bibfield
  {journal} {\bibinfo  {journal} {Phys. Rev. Lett.}\ }\textbf {\bibinfo
  {volume} {96}},\ \bibinfo {pages} {246804} (\bibinfo {year}
  {2006})}\BibitemShut {NoStop}%
\bibitem [{\citenamefont {Yamauchi}\ \emph {et~al.}(2011)\citenamefont
  {Yamauchi}, \citenamefont {Sekiguchi}, \citenamefont {Chida}, \citenamefont
  {Arakawa}, \citenamefont {Nakamura}, \citenamefont {Kobayashi}, \citenamefont
  {Ono}, \citenamefont {Fujii},\ and\ \citenamefont {Sakano}}]{Yamauchi2011}%
  \BibitemOpen
  \bibfield  {author} {\bibinfo {author} {\bibfnamefont {Y.}~\bibnamefont
  {Yamauchi}}, \bibinfo {author} {\bibfnamefont {K.}~\bibnamefont {Sekiguchi}},
  \bibinfo {author} {\bibfnamefont {K.}~\bibnamefont {Chida}}, \bibinfo
  {author} {\bibfnamefont {T.}~\bibnamefont {Arakawa}}, \bibinfo {author}
  {\bibfnamefont {S.}~\bibnamefont {Nakamura}}, \bibinfo {author}
  {\bibfnamefont {K.}~\bibnamefont {Kobayashi}}, \bibinfo {author}
  {\bibfnamefont {T.}~\bibnamefont {Ono}}, \bibinfo {author} {\bibfnamefont
  {T.}~\bibnamefont {Fujii}},\ and\ \bibinfo {author} {\bibfnamefont
  {R.}~\bibnamefont {Sakano}},\ }\bibfield  {title} {\bibinfo {title}
  {Evolution of the {K}ondo effect in a quantum dot probed by shot noise},\
  }\href {https://doi.org/10.1103/PhysRevLett.106.176601} {\bibfield  {journal}
  {\bibinfo  {journal} {Phys. Rev. Lett.}\ }\textbf {\bibinfo {volume} {106}},\
  \bibinfo {pages} {176601} (\bibinfo {year} {2011})}\BibitemShut {NoStop}%
\bibitem [{\citenamefont {Chen}\ \emph {et~al.}(2023)\citenamefont {Chen},
  \citenamefont {Lowder}, \citenamefont {Bakali}, \citenamefont {Andrews},
  \citenamefont {Schrenk}, \citenamefont {Waas}, \citenamefont {Svagera},
  \citenamefont {Eguchi}, \citenamefont {Prochaska}, \citenamefont {Wang},
  \citenamefont {Setty}, \citenamefont {Sur}, \citenamefont {Si}, \citenamefont
  {Paschen},\ and\ \citenamefont {Natelson}}]{Chen2023}%
  \BibitemOpen
  \bibfield  {author} {\bibinfo {author} {\bibfnamefont {L.}~\bibnamefont
  {Chen}}, \bibinfo {author} {\bibfnamefont {D.~T.}\ \bibnamefont {Lowder}},
  \bibinfo {author} {\bibfnamefont {E.}~\bibnamefont {Bakali}}, \bibinfo
  {author} {\bibfnamefont {A.~M.}\ \bibnamefont {Andrews}}, \bibinfo {author}
  {\bibfnamefont {W.}~\bibnamefont {Schrenk}}, \bibinfo {author} {\bibfnamefont
  {M.}~\bibnamefont {Waas}}, \bibinfo {author} {\bibfnamefont {R.}~\bibnamefont
  {Svagera}}, \bibinfo {author} {\bibfnamefont {G.}~\bibnamefont {Eguchi}},
  \bibinfo {author} {\bibfnamefont {L.}~\bibnamefont {Prochaska}}, \bibinfo
  {author} {\bibfnamefont {Y.}~\bibnamefont {Wang}}, \bibinfo {author}
  {\bibfnamefont {C.}~\bibnamefont {Setty}}, \bibinfo {author} {\bibfnamefont
  {S.}~\bibnamefont {Sur}}, \bibinfo {author} {\bibfnamefont {Q.}~\bibnamefont
  {Si}}, \bibinfo {author} {\bibfnamefont {S.}~\bibnamefont {Paschen}},\ and\
  \bibinfo {author} {\bibfnamefont {D.}~\bibnamefont {Natelson}},\ }\bibfield
  {title} {\bibinfo {title} {Shot noise in a strange metal},\ }\href
  {https://doi.org/10.1126/science.abq6100} {\bibfield  {journal} {\bibinfo
  {journal} {Science}\ }\textbf {\bibinfo {volume} {382}},\ \bibinfo {pages}
  {907} (\bibinfo {year} {2023})}\BibitemShut {NoStop}%
\bibitem [{\citenamefont {Wang}\ \emph {et~al.}(2024)\citenamefont {Wang},
  \citenamefont {Setty}, \citenamefont {Sur}, \citenamefont {Chen},
  \citenamefont {Paschen}, \citenamefont {Natelson},\ and\ \citenamefont
  {Si}}]{Wang2024}%
  \BibitemOpen
  \bibfield  {author} {\bibinfo {author} {\bibfnamefont {Y.}~\bibnamefont
  {Wang}}, \bibinfo {author} {\bibfnamefont {C.}~\bibnamefont {Setty}},
  \bibinfo {author} {\bibfnamefont {S.}~\bibnamefont {Sur}}, \bibinfo {author}
  {\bibfnamefont {L.}~\bibnamefont {Chen}}, \bibinfo {author} {\bibfnamefont
  {S.}~\bibnamefont {Paschen}}, \bibinfo {author} {\bibfnamefont
  {D.}~\bibnamefont {Natelson}},\ and\ \bibinfo {author} {\bibfnamefont
  {Q.}~\bibnamefont {Si}},\ }\bibfield  {title} {\bibinfo {title} {Shot noise
  and universal {F}ano factor as a characterization of strongly correlated
  metals},\ }\href {https://doi.org/10.1103/PhysRevResearch.6.L042045}
  {\bibfield  {journal} {\bibinfo  {journal} {Phys. Rev. Res.}\ }\textbf
  {\bibinfo {volume} {6}},\ \bibinfo {pages} {L042045} (\bibinfo {year}
  {2024})}\BibitemShut {NoStop}%
\bibitem [{\citenamefont {Zhang}\ \emph
  {et~al.}(2025{\natexlab{a}})\citenamefont {Zhang}, \citenamefont {Gornyi},\
  and\ \citenamefont {Gefen}}]{Zhang2025b}%
  \BibitemOpen
  \bibfield  {author} {\bibinfo {author} {\bibfnamefont {G.}~\bibnamefont
  {Zhang}}, \bibinfo {author} {\bibfnamefont {I.}~\bibnamefont {Gornyi}},\ and\
  \bibinfo {author} {\bibfnamefont {Y.}~\bibnamefont {Gefen}},\ }\href@noop {}
  {\bibinfo {title} {Can out-of-equilibrium linear response reveal anyonic
  statistics?}} (\bibinfo {year} {2025}{\natexlab{a}}),\ \Eprint
  {https://arxiv.org/abs/2510.03985} {arXiv:2510.03985 [cond-mat.mes-hall]}
  \BibitemShut {NoStop}%
\bibitem [{\citenamefont {Martin}(2005)}]{Martin2005}%
  \BibitemOpen
  \bibfield  {author} {\bibinfo {author} {\bibfnamefont {T.}~\bibnamefont
  {Martin}},\ }\bibinfo {title} {Noise in mesoscopic physics},\ in\ \href
  {https://doi.org/10.1016/S0924-8099(05)80047-2} {\emph {\bibinfo {booktitle}
  {Nanophysics: Coherence and Transport}}},\ \bibinfo {series and number} {Les
  Houches, Session LXXXI},\ \bibinfo {editor} {edited by\ \bibinfo {editor}
  {\bibfnamefont {H.}~\bibnamefont {Bouchiat}}, \bibinfo {editor}
  {\bibfnamefont {Y.}~\bibnamefont {Gefen}}, \bibinfo {editor} {\bibfnamefont
  {S.}~\bibnamefont {Gu{\'e}ron}}, \bibinfo {editor} {\bibfnamefont
  {G.}~\bibnamefont {Montambaux}},\ and\ \bibinfo {editor} {\bibfnamefont
  {J.}~\bibnamefont {Dalibard}}}\ (\bibinfo  {publisher} {Elsevier},\ \bibinfo
  {year} {2005})\ p.\ \bibinfo {pages} {283}\BibitemShut {NoStop}%
\bibitem [{\citenamefont {Popoff}\ \emph {et~al.}(2022)\citenamefont {Popoff},
  \citenamefont {Rech}, \citenamefont {Jonckheere}, \citenamefont {Raymond},
  \citenamefont {Gr\'emaud}, \citenamefont {Malherbe},\ and\ \citenamefont
  {Martin}}]{Popoff2022}%
  \BibitemOpen
  \bibfield  {author} {\bibinfo {author} {\bibfnamefont {A.}~\bibnamefont
  {Popoff}}, \bibinfo {author} {\bibfnamefont {J.}~\bibnamefont {Rech}},
  \bibinfo {author} {\bibfnamefont {T.}~\bibnamefont {Jonckheere}}, \bibinfo
  {author} {\bibfnamefont {L.}~\bibnamefont {Raymond}}, \bibinfo {author}
  {\bibfnamefont {B.}~\bibnamefont {Gr\'emaud}}, \bibinfo {author}
  {\bibfnamefont {S.}~\bibnamefont {Malherbe}},\ and\ \bibinfo {author}
  {\bibfnamefont {T.}~\bibnamefont {Martin}},\ }\bibfield  {title} {\bibinfo
  {title} {Scattering theory of non-equilibrium noise and delta {T} current
  fluctuations through a quantum dot},\ }\href
  {https://doi.org/10.1088/1361-648x/ac5200} {\bibfield  {journal} {\bibinfo
  {journal} {J. Phys.: Condens. Matter}\ }\textbf {\bibinfo {volume} {34}},\
  \bibinfo {pages} {185301} (\bibinfo {year} {2022})}\BibitemShut {NoStop}%
\bibitem [{\citenamefont {Lumbroso}\ \emph {et~al.}(2018)\citenamefont
  {Lumbroso}, \citenamefont {Simine}, \citenamefont {Nitzan}, \citenamefont
  {Segal},\ and\ \citenamefont {Tal}}]{Lumbroso2018}%
  \BibitemOpen
  \bibfield  {author} {\bibinfo {author} {\bibfnamefont {O.~S.}\ \bibnamefont
  {Lumbroso}}, \bibinfo {author} {\bibfnamefont {L.}~\bibnamefont {Simine}},
  \bibinfo {author} {\bibfnamefont {A.}~\bibnamefont {Nitzan}}, \bibinfo
  {author} {\bibfnamefont {D.}~\bibnamefont {Segal}},\ and\ \bibinfo {author}
  {\bibfnamefont {O.}~\bibnamefont {Tal}},\ }\bibfield  {title} {\bibinfo
  {title} {Electronic noise due to temperature differences in atomic-scale
  junctions},\ }\href {https://doi.org/10.1038/s41586-018-0592-2} {\bibfield
  {journal} {\bibinfo  {journal} {Nature}\ }\textbf {\bibinfo {volume} {562}},\
  \bibinfo {pages} {240} (\bibinfo {year} {2018})}\BibitemShut {NoStop}%
\bibitem [{\citenamefont {Sivre}\ \emph {et~al.}(2019)\citenamefont {Sivre},
  \citenamefont {Duprez}, \citenamefont {Anthore}, \citenamefont {Aassime},
  \citenamefont {Parmentier}, \citenamefont {Cavanna}, \citenamefont {Ouerghi},
  \citenamefont {Gennser},\ and\ \citenamefont {Pierre}}]{Sivre2019}%
  \BibitemOpen
  \bibfield  {author} {\bibinfo {author} {\bibfnamefont {E.}~\bibnamefont
  {Sivre}}, \bibinfo {author} {\bibfnamefont {H.}~\bibnamefont {Duprez}},
  \bibinfo {author} {\bibfnamefont {A.}~\bibnamefont {Anthore}}, \bibinfo
  {author} {\bibfnamefont {A.}~\bibnamefont {Aassime}}, \bibinfo {author}
  {\bibfnamefont {F.~D.}\ \bibnamefont {Parmentier}}, \bibinfo {author}
  {\bibfnamefont {A.}~\bibnamefont {Cavanna}}, \bibinfo {author} {\bibfnamefont
  {A.}~\bibnamefont {Ouerghi}}, \bibinfo {author} {\bibfnamefont
  {U.}~\bibnamefont {Gennser}},\ and\ \bibinfo {author} {\bibfnamefont
  {F.}~\bibnamefont {Pierre}},\ }\bibfield  {title} {\bibinfo {title}
  {Electronic heat flow and thermal shot noise in quantum circuits},\ }\href
  {https://doi.org/10.1038/s41467-019-13566-8} {\bibfield  {journal} {\bibinfo
  {journal} {Nat. Commun.}\ }\textbf {\bibinfo {volume} {10}},\ \bibinfo
  {pages} {5638} (\bibinfo {year} {2019})}\BibitemShut {NoStop}%
\bibitem [{\citenamefont {St\"abler}\ and\ \citenamefont
  {Sukhorukov}(2023)}]{Stabler2023}%
  \BibitemOpen
  \bibfield  {author} {\bibinfo {author} {\bibfnamefont {F.}~\bibnamefont
  {St\"abler}}\ and\ \bibinfo {author} {\bibfnamefont {E.}~\bibnamefont
  {Sukhorukov}},\ }\bibfield  {title} {\bibinfo {title} {Mesoscopic heat
  multiplier and fractionalizer},\ }\href
  {https://doi.org/10.1103/PhysRevB.108.235405} {\bibfield  {journal} {\bibinfo
   {journal} {Phys. Rev. B}\ }\textbf {\bibinfo {volume} {108}},\ \bibinfo
  {pages} {235405} (\bibinfo {year} {2023})}\BibitemShut {NoStop}%
\bibitem [{\citenamefont {Roura-Bas}\ \emph {et~al.}(2018)\citenamefont
  {Roura-Bas}, \citenamefont {Arrachea},\ and\ \citenamefont
  {Fradkin}}]{RouraBas2018}%
  \BibitemOpen
  \bibfield  {author} {\bibinfo {author} {\bibfnamefont {P.}~\bibnamefont
  {Roura-Bas}}, \bibinfo {author} {\bibfnamefont {L.}~\bibnamefont
  {Arrachea}},\ and\ \bibinfo {author} {\bibfnamefont {E.}~\bibnamefont
  {Fradkin}},\ }\bibfield  {title} {\bibinfo {title} {Enhanced thermoelectric
  response in the fractional quantum {H}all effect},\ }\href
  {https://doi.org/10.1103/PhysRevB.97.081104} {\bibfield  {journal} {\bibinfo
  {journal} {Phys. Rev. B}\ }\textbf {\bibinfo {volume} {97}},\ \bibinfo
  {pages} {081104(R)} (\bibinfo {year} {2018})}\BibitemShut {NoStop}%
\bibitem [{\citenamefont {Zhang}\ \emph {et~al.}(2026)\citenamefont {Zhang},
  \citenamefont {Campagnano}, \citenamefont {Giuliano}, \citenamefont
  {Gornyi},\ and\ \citenamefont {Safi}}]{Zhang2026}%
  \BibitemOpen
  \bibfield  {author} {\bibinfo {author} {\bibfnamefont {G.}~\bibnamefont
  {Zhang}}, \bibinfo {author} {\bibfnamefont {G.}~\bibnamefont {Campagnano}},
  \bibinfo {author} {\bibfnamefont {D.}~\bibnamefont {Giuliano}}, \bibinfo
  {author} {\bibfnamefont {I.}~\bibnamefont {Gornyi}},\ and\ \bibinfo {author}
  {\bibfnamefont {I.}~\bibnamefont {Safi}},\ }\href@noop {} {\bibinfo {title}
  {Exact fluctuation relations in voltage- and temperature-biased
  {L}aughlin-edge constrictions}} (\bibinfo {year} {2026}),\ \Eprint
  {https://arxiv.org/abs/2608.30535} {arXiv:2608.30535 [cond-mat.mes-hall]}
  \BibitemShut {NoStop}%
\bibitem [{\citenamefont {Nguyen}\ \emph {et~al.}(2024)\citenamefont {Nguyen},
  \citenamefont {Nguyen},\ and\ \citenamefont {Kiselev}}]{Nguyen2024}%
  \BibitemOpen
  \bibfield  {author} {\bibinfo {author} {\bibfnamefont {T.~K.~T.}\
  \bibnamefont {Nguyen}}, \bibinfo {author} {\bibfnamefont {H.~Q.}\
  \bibnamefont {Nguyen}},\ and\ \bibinfo {author} {\bibfnamefont {M.~N.}\
  \bibnamefont {Kiselev}},\ }\bibfield  {title} {\bibinfo {title}
  {Thermoelectric transport across a tunnel contact between two charge {K}ondo
  circuits: Beyond perturbation theory},\ }\href
  {https://doi.org/10.1103/PhysRevB.109.115139} {\bibfield  {journal} {\bibinfo
   {journal} {Phys. Rev. B}\ }\textbf {\bibinfo {volume} {109}},\ \bibinfo
  {pages} {115139} (\bibinfo {year} {2024})}\BibitemShut {NoStop}%
\bibitem [{\citenamefont {Giuliano}\ \emph {et~al.}(2022)\citenamefont
  {Giuliano}, \citenamefont {Nava}, \citenamefont {Egger}, \citenamefont
  {Sodano},\ and\ \citenamefont {Buccheri}}]{Buccheri2022a}%
  \BibitemOpen
  \bibfield  {author} {\bibinfo {author} {\bibfnamefont {D.}~\bibnamefont
  {Giuliano}}, \bibinfo {author} {\bibfnamefont {A.}~\bibnamefont {Nava}},
  \bibinfo {author} {\bibfnamefont {R.}~\bibnamefont {Egger}}, \bibinfo
  {author} {\bibfnamefont {P.}~\bibnamefont {Sodano}},\ and\ \bibinfo {author}
  {\bibfnamefont {F.}~\bibnamefont {Buccheri}},\ }\bibfield  {title} {\bibinfo
  {title} {Multiparticle scattering and breakdown of the {W}iedemann-{F}ranz
  law at a junction of {$N$} interacting quantum wires},\ }\href
  {https://doi.org/10.1103/PhysRevB.105.035419} {\bibfield  {journal} {\bibinfo
   {journal} {Phys. Rev. B}\ }\textbf {\bibinfo {volume} {105}},\ \bibinfo
  {pages} {035419} (\bibinfo {year} {2022})}\BibitemShut {NoStop}%
\bibitem [{\citenamefont {Buccheri}\ \emph {et~al.}(2022)\citenamefont
  {Buccheri}, \citenamefont {Nava}, \citenamefont {Egger}, \citenamefont
  {Sodano},\ and\ \citenamefont {Giuliano}}]{Buccheri2022b}%
  \BibitemOpen
  \bibfield  {author} {\bibinfo {author} {\bibfnamefont {F.}~\bibnamefont
  {Buccheri}}, \bibinfo {author} {\bibfnamefont {A.}~\bibnamefont {Nava}},
  \bibinfo {author} {\bibfnamefont {R.}~\bibnamefont {Egger}}, \bibinfo
  {author} {\bibfnamefont {P.}~\bibnamefont {Sodano}},\ and\ \bibinfo {author}
  {\bibfnamefont {D.}~\bibnamefont {Giuliano}},\ }\bibfield  {title} {\bibinfo
  {title} {Violation of the {W}iedemann-{F}ranz law in the topological {K}ondo
  model},\ }\href {https://doi.org/10.1103/physrevb.105.l081403} {\bibfield
  {journal} {\bibinfo  {journal} {Phys. Rev. B}\ }\textbf {\bibinfo {volume}
  {105}},\ \bibinfo {pages} {L081403} (\bibinfo {year} {2022})}\BibitemShut
  {NoStop}%
\bibitem [{\citenamefont {Pavlov}\ and\ \citenamefont
  {Kiselev}(2026{\natexlab{a}})}]{Pavlov2025a}%
  \BibitemOpen
  \bibfield  {author} {\bibinfo {author} {\bibfnamefont {A.~I.}\ \bibnamefont
  {Pavlov}}\ and\ \bibinfo {author} {\bibfnamefont {M.~N.}\ \bibnamefont
  {Kiselev}},\ }\bibfield  {title} {\bibinfo {title} {Universal relations
  between thermoelectrics and noise in mesoscopic transport across a tunnel
  junction},\ }\href {https://doi.org/10.1103/h5ty-45rf} {\bibfield  {journal}
  {\bibinfo  {journal} {Phys. Rev. Lett.}\ }\textbf {\bibinfo {volume} {136}},\
  \bibinfo {pages} {046301} (\bibinfo {year} {2026}{\natexlab{a}})}\BibitemShut
  {NoStop}%
\bibitem [{\citenamefont {Onsager}(1931)}]{Onsager1931}%
  \BibitemOpen
  \bibfield  {author} {\bibinfo {author} {\bibfnamefont {L.}~\bibnamefont
  {Onsager}},\ }\bibfield  {title} {\bibinfo {title} {Reciprocal relations in
  irreversible processes. {I.}},\ }\href
  {https://doi.org/10.1103/PhysRev.37.405} {\bibfield  {journal} {\bibinfo
  {journal} {Phys. Rev.}\ }\textbf {\bibinfo {volume} {37}},\ \bibinfo {pages}
  {405} (\bibinfo {year} {1931})}\BibitemShut {NoStop}%
\bibitem [{\citenamefont {Larocque}\ \emph {et~al.}(2020)\citenamefont
  {Larocque}, \citenamefont {Pinsolle}, \citenamefont {Lupien},\ and\
  \citenamefont {Reulet}}]{Larocque2020}%
  \BibitemOpen
  \bibfield  {author} {\bibinfo {author} {\bibfnamefont {S.}~\bibnamefont
  {Larocque}}, \bibinfo {author} {\bibfnamefont {E.}~\bibnamefont {Pinsolle}},
  \bibinfo {author} {\bibfnamefont {C.}~\bibnamefont {Lupien}},\ and\ \bibinfo
  {author} {\bibfnamefont {B.}~\bibnamefont {Reulet}},\ }\bibfield  {title}
  {\bibinfo {title} {Shot noise of a temperature-biased tunnel junction},\
  }\href {https://doi.org/10.1103/PhysRevLett.125.106801} {\bibfield  {journal}
  {\bibinfo  {journal} {Phys. Rev. Lett.}\ }\textbf {\bibinfo {volume} {125}},\
  \bibinfo {pages} {106801} (\bibinfo {year} {2020})}\BibitemShut {NoStop}%
\bibitem [{\citenamefont {Tamir}\ \emph {et~al.}(2022)\citenamefont {Tamir},
  \citenamefont {Caspari}, \citenamefont {Rolf}, \citenamefont {Lotze},\ and\
  \citenamefont {Franke}}]{Tamir2022}%
  \BibitemOpen
  \bibfield  {author} {\bibinfo {author} {\bibfnamefont {I.}~\bibnamefont
  {Tamir}}, \bibinfo {author} {\bibfnamefont {V.}~\bibnamefont {Caspari}},
  \bibinfo {author} {\bibfnamefont {D.}~\bibnamefont {Rolf}}, \bibinfo {author}
  {\bibfnamefont {C.}~\bibnamefont {Lotze}},\ and\ \bibinfo {author}
  {\bibfnamefont {K.~J.}\ \bibnamefont {Franke}},\ }\bibfield  {title}
  {\bibinfo {title} {Shot-noise measurements of single-atom junctions using a
  scanning tunneling microscope},\ }\href {https://doi.org/10.1063/5.0078917}
  {\bibfield  {journal} {\bibinfo  {journal} {Rev. Sci. Instrum.}\ }\textbf
  {\bibinfo {volume} {93}},\ \bibinfo {pages} {023702} (\bibinfo {year}
  {2022})}\BibitemShut {NoStop}%
\bibitem [{\citenamefont {Farahi}\ \emph {et~al.}(2023)\citenamefont {Farahi},
  \citenamefont {Chiu}, \citenamefont {Liu}, \citenamefont {Papic},
  \citenamefont {Watanabe}, \citenamefont {Taniguchi}, \citenamefont
  {Zaletel},\ and\ \citenamefont {Yazdani}}]{Farahi2023}%
  \BibitemOpen
  \bibfield  {author} {\bibinfo {author} {\bibfnamefont {G.}~\bibnamefont
  {Farahi}}, \bibinfo {author} {\bibfnamefont {C.-L.}\ \bibnamefont {Chiu}},
  \bibinfo {author} {\bibfnamefont {X.}~\bibnamefont {Liu}}, \bibinfo {author}
  {\bibfnamefont {Z.}~\bibnamefont {Papic}}, \bibinfo {author} {\bibfnamefont
  {K.}~\bibnamefont {Watanabe}}, \bibinfo {author} {\bibfnamefont
  {T.}~\bibnamefont {Taniguchi}}, \bibinfo {author} {\bibfnamefont {M.~P.}\
  \bibnamefont {Zaletel}},\ and\ \bibinfo {author} {\bibfnamefont
  {A.}~\bibnamefont {Yazdani}},\ }\bibfield  {title} {\bibinfo {title} {Broken
  symmetries and excitation spectra of interacting electrons in partially
  filled {L}andau levels},\ }\href {https://doi.org/10.1038/s41567-023-02126-z}
  {\bibfield  {journal} {\bibinfo  {journal} {Nature Physics}\ }\textbf
  {\bibinfo {volume} {19}},\ \bibinfo {pages} {1482} (\bibinfo {year}
  {2023})}\BibitemShut {NoStop}%
\bibitem [{\citenamefont {Karimi}\ and\ \citenamefont
  {Pekola}(2018)}]{Karimi2018}%
  \BibitemOpen
  \bibfield  {author} {\bibinfo {author} {\bibfnamefont {B.}~\bibnamefont
  {Karimi}}\ and\ \bibinfo {author} {\bibfnamefont {J.~P.}\ \bibnamefont
  {Pekola}},\ }\bibfield  {title} {\bibinfo {title} {Noninvasive thermometer
  based on the zero-bias anomaly of a superconducting junction for
  ultrasensitive calorimetry},\ }\href
  {https://doi.org/10.1103/PhysRevApplied.10.054048} {\bibfield  {journal}
  {\bibinfo  {journal} {Phys. Rev. Appl.}\ }\textbf {\bibinfo {volume} {10}},\
  \bibinfo {pages} {054048} (\bibinfo {year} {2018})}\BibitemShut {NoStop}%
\bibitem [{\citenamefont {Karimi}\ \emph {et~al.}(2020)\citenamefont {Karimi},
  \citenamefont {Brange}, \citenamefont {Samuelsson},\ and\ \citenamefont
  {Pekola}}]{Karimi2020}%
  \BibitemOpen
  \bibfield  {author} {\bibinfo {author} {\bibfnamefont {B.}~\bibnamefont
  {Karimi}}, \bibinfo {author} {\bibfnamefont {F.}~\bibnamefont {Brange}},
  \bibinfo {author} {\bibfnamefont {P.}~\bibnamefont {Samuelsson}},\ and\
  \bibinfo {author} {\bibfnamefont {J.~P.}\ \bibnamefont {Pekola}},\ }\bibfield
   {title} {\bibinfo {title} {Reaching the ultimate energy resolution of a
  quantum detector},\ }\href {https://doi.org/10.1038/s41467-019-14247-2}
  {\bibfield  {journal} {\bibinfo  {journal} {Nat. Commun.}\ }\textbf {\bibinfo
  {volume} {11}},\ \bibinfo {pages} {367} (\bibinfo {year} {2020})}\BibitemShut
  {NoStop}%
\bibitem [{\citenamefont {Pekola}\ and\ \citenamefont
  {Karimi}(2021)}]{Pekola2021}%
  \BibitemOpen
  \bibfield  {author} {\bibinfo {author} {\bibfnamefont {J.~P.}\ \bibnamefont
  {Pekola}}\ and\ \bibinfo {author} {\bibfnamefont {B.}~\bibnamefont
  {Karimi}},\ }\bibfield  {title} {\bibinfo {title} {Colloquium: Quantum heat
  transport in condensed matter systems},\ }\href
  {https://doi.org/10.1103/RevModPhys.93.041001} {\bibfield  {journal}
  {\bibinfo  {journal} {Rev. Mod. Phys.}\ }\textbf {\bibinfo {volume} {93}},\
  \bibinfo {pages} {041001} (\bibinfo {year} {2021})}\BibitemShut {NoStop}%
\bibitem [{\citenamefont {Kamenev}(2005)}]{Kamenev2005}%
  \BibitemOpen
  \bibfield  {author} {\bibinfo {author} {\bibfnamefont {A.}~\bibnamefont
  {Kamenev}},\ }\bibfield  {title} {\bibinfo {title} {Many-body theory of
  non-equilibrium systems},\ }in\ \href
  {https://doi.org/10.1016/S0924-8099(05)80045-9} {\emph {\bibinfo {booktitle}
  {Nanophysics: Coherence and Transport}}},\ \bibinfo {series} {Les Houches},
  Vol.~\bibinfo {volume} {81},\ \bibinfo {editor} {edited by\ \bibinfo {editor}
  {\bibfnamefont {H.}~\bibnamefont {Bouchiat}}, \bibinfo {editor}
  {\bibfnamefont {Y.}~\bibnamefont {Gefen}}, \bibinfo {editor} {\bibfnamefont
  {S.}~\bibnamefont {Gu\'eron}}, \bibinfo {editor} {\bibfnamefont
  {G.}~\bibnamefont {Montambaux}},\ and\ \bibinfo {editor} {\bibfnamefont
  {J.}~\bibnamefont {Dalibard}}}\ (\bibinfo  {publisher} {Elsevier},\ \bibinfo
  {year} {2005})\ pp.\ \bibinfo {pages} {177 -- 246}\BibitemShut {NoStop}%
\bibitem [{\citenamefont {Andreev}\ and\ \citenamefont
  {Matveev}(2001)}]{Andreev2002}%
  \BibitemOpen
  \bibfield  {author} {\bibinfo {author} {\bibfnamefont {A.~V.}\ \bibnamefont
  {Andreev}}\ and\ \bibinfo {author} {\bibfnamefont {K.~A.}\ \bibnamefont
  {Matveev}},\ }\bibfield  {title} {\bibinfo {title} {Coulomb blockade
  oscillations in the thermopower of open quantum dots},\ }\href
  {https://doi.org/10.1103/PhysRevLett.86.280} {\bibfield  {journal} {\bibinfo
  {journal} {Phys. Rev. Lett.}\ }\textbf {\bibinfo {volume} {86}},\ \bibinfo
  {pages} {280} (\bibinfo {year} {2001})}\BibitemShut {NoStop}%
\bibitem [{\citenamefont {Nguyen}\ \emph {et~al.}(2010)\citenamefont {Nguyen},
  \citenamefont {Kiselev},\ and\ \citenamefont {Kravtsov}}]{Nguyen2010}%
  \BibitemOpen
  \bibfield  {author} {\bibinfo {author} {\bibfnamefont {T.~K.~T.}\
  \bibnamefont {Nguyen}}, \bibinfo {author} {\bibfnamefont {M.~N.}\
  \bibnamefont {Kiselev}},\ and\ \bibinfo {author} {\bibfnamefont {V.~E.}\
  \bibnamefont {Kravtsov}},\ }\bibfield  {title} {\bibinfo {title}
  {Thermoelectric transport through a quantum dot: {E}ffects of asymmetry in
  {K}ondo channels},\ }\href {https://doi.org/10.1103/PhysRevB.82.113306}
  {\bibfield  {journal} {\bibinfo  {journal} {Phys. Rev. B}\ }\textbf {\bibinfo
  {volume} {82}},\ \bibinfo {pages} {113306} (\bibinfo {year}
  {2010})}\BibitemShut {NoStop}%
\bibitem [{\citenamefont {Benenti}\ \emph {et~al.}(2017)\citenamefont
  {Benenti}, \citenamefont {Casati}, \citenamefont {Saito},\ and\ \citenamefont
  {Whitney}}]{Benenti2017}%
  \BibitemOpen
  \bibfield  {author} {\bibinfo {author} {\bibfnamefont {G.}~\bibnamefont
  {Benenti}}, \bibinfo {author} {\bibfnamefont {G.}~\bibnamefont {Casati}},
  \bibinfo {author} {\bibfnamefont {K.}~\bibnamefont {Saito}},\ and\ \bibinfo
  {author} {\bibfnamefont {R.~S.}\ \bibnamefont {Whitney}},\ }\bibfield
  {title} {\bibinfo {title} {Fundamental aspects of steady-state conversion of
  heat to work at the nanoscale},\ }\href
  {https://doi.org/10.1016/j.physrep.2017.05.008} {\bibfield  {journal}
  {\bibinfo  {journal} {Phys. Rep.}\ }\textbf {\bibinfo {volume} {694}},\
  \bibinfo {pages} {1} (\bibinfo {year} {2017})}\BibitemShut {NoStop}%
\bibitem [{\citenamefont {Matveev}\ and\ \citenamefont
  {Andreev}(2002)}]{Matveev2002}%
  \BibitemOpen
  \bibfield  {author} {\bibinfo {author} {\bibfnamefont {K.~A.}\ \bibnamefont
  {Matveev}}\ and\ \bibinfo {author} {\bibfnamefont {A.~V.}\ \bibnamefont
  {Andreev}},\ }\bibfield  {title} {\bibinfo {title} {Thermopower of a
  single-electron transistor in the regime of strong inelastic cotunneling},\
  }\href {https://doi.org/10.1103/PhysRevB.66.045301} {\bibfield  {journal}
  {\bibinfo  {journal} {Phys. Rev. B}\ }\textbf {\bibinfo {volume} {66}},\
  \bibinfo {pages} {045301} (\bibinfo {year} {2002})}\BibitemShut {NoStop}%
\bibitem [{\citenamefont {Altland}\ \emph {et~al.}(2019)\citenamefont
  {Altland}, \citenamefont {Bagrets},\ and\ \citenamefont
  {Kamenev}}]{Altland2019}%
  \BibitemOpen
  \bibfield  {author} {\bibinfo {author} {\bibfnamefont {A.}~\bibnamefont
  {Altland}}, \bibinfo {author} {\bibfnamefont {D.}~\bibnamefont {Bagrets}},\
  and\ \bibinfo {author} {\bibfnamefont {A.}~\bibnamefont {Kamenev}},\
  }\bibfield  {title} {\bibinfo {title} {Sachdev-{Y}e-{K}itaev
  non-{F}ermi-liquid correlations in nanoscopic quantum transport},\ }\href
  {https://doi.org/10.1103/PhysRevLett.123.226801} {\bibfield  {journal}
  {\bibinfo  {journal} {Phys. Rev. Lett.}\ }\textbf {\bibinfo {volume} {123}},\
  \bibinfo {pages} {226801} (\bibinfo {year} {2019})}\BibitemShut {NoStop}%
\bibitem [{\citenamefont {Pavlov}\ and\ \citenamefont
  {Kiselev}(2021)}]{Pavlov2020}%
  \BibitemOpen
  \bibfield  {author} {\bibinfo {author} {\bibfnamefont {A.~I.}\ \bibnamefont
  {Pavlov}}\ and\ \bibinfo {author} {\bibfnamefont {M.~N.}\ \bibnamefont
  {Kiselev}},\ }\bibfield  {title} {\bibinfo {title} {Quantum thermal transport
  in the charged {S}achdev-{Y}e-{K}itaev model: Thermoelectric {C}oulomb
  blockade},\ }\href {https://doi.org/10.1103/PhysRevB.103.L201107} {\bibfield
  {journal} {\bibinfo  {journal} {Phys. Rev. B}\ }\textbf {\bibinfo {volume}
  {103}},\ \bibinfo {pages} {L201107} (\bibinfo {year} {2021})}\BibitemShut
  {NoStop}%
\bibitem [{\citenamefont {Parcollet}\ \emph {et~al.}(1998)\citenamefont
  {Parcollet}, \citenamefont {Georges}, \citenamefont {Kotliar},\ and\
  \citenamefont {Sengupta}}]{Parcollet1998}%
  \BibitemOpen
  \bibfield  {author} {\bibinfo {author} {\bibfnamefont {O.}~\bibnamefont
  {Parcollet}}, \bibinfo {author} {\bibfnamefont {A.}~\bibnamefont {Georges}},
  \bibinfo {author} {\bibfnamefont {G.}~\bibnamefont {Kotliar}},\ and\ \bibinfo
  {author} {\bibfnamefont {A.}~\bibnamefont {Sengupta}},\ }\bibfield  {title}
  {\bibinfo {title} {Overscreened multichannel {$\mathrm{SU}(N)$} {K}ondo
  model: Large-{$N$} solution and conformal field theory},\ }\href
  {https://doi.org/10.1103/PhysRevB.58.3794} {\bibfield  {journal} {\bibinfo
  {journal} {Phys. Rev. B}\ }\textbf {\bibinfo {volume} {58}},\ \bibinfo
  {pages} {3794} (\bibinfo {year} {1998})}\BibitemShut {NoStop}%
\bibitem [{\citenamefont {Faulkner}\ \emph {et~al.}(2011)\citenamefont
  {Faulkner}, \citenamefont {Iqbal}, \citenamefont {Liu}, \citenamefont
  {McGreevy},\ and\ \citenamefont {Vegh}}]{Faulkner2011}%
  \BibitemOpen
  \bibfield  {author} {\bibinfo {author} {\bibfnamefont {T.}~\bibnamefont
  {Faulkner}}, \bibinfo {author} {\bibfnamefont {N.}~\bibnamefont {Iqbal}},
  \bibinfo {author} {\bibfnamefont {H.}~\bibnamefont {Liu}}, \bibinfo {author}
  {\bibfnamefont {J.}~\bibnamefont {McGreevy}},\ and\ \bibinfo {author}
  {\bibfnamefont {D.}~\bibnamefont {Vegh}},\ }\bibfield  {title} {\bibinfo
  {title} {Holographic non-{F}ermi-liquid fixed points},\ }\href
  {https://doi.org/10.1098/rsta.2010.0354} {\bibfield  {journal} {\bibinfo
  {journal} {Phil. Trans. R. Soc. A}\ }\textbf {\bibinfo {volume} {369}},\
  \bibinfo {pages} {1640} (\bibinfo {year} {2011})}\BibitemShut {NoStop}%
\bibitem [{\citenamefont {Sachdev}(2015)}]{Sachdev2015}%
  \BibitemOpen
  \bibfield  {author} {\bibinfo {author} {\bibfnamefont {S.}~\bibnamefont
  {Sachdev}},\ }\bibfield  {title} {\bibinfo {title} {Bekenstein-{H}awking
  entropy and strange metals},\ }\href
  {https://doi.org/10.1103/PhysRevX.5.041025} {\bibfield  {journal} {\bibinfo
  {journal} {Phys. Rev. X}\ }\textbf {\bibinfo {volume} {5}},\ \bibinfo {pages}
  {041025} (\bibinfo {year} {2015})}\BibitemShut {NoStop}%
\bibitem [{\citenamefont {Nguyen}\ \emph {et~al.}(2026)\citenamefont {Nguyen},
  \citenamefont {Rech}, \citenamefont {Martin},\ and\ \citenamefont
  {Kiselev}}]{Nguyen2026}%
  \BibitemOpen
  \bibfield  {author} {\bibinfo {author} {\bibfnamefont {T.~K.~T.}\
  \bibnamefont {Nguyen}}, \bibinfo {author} {\bibfnamefont {J.}~\bibnamefont
  {Rech}}, \bibinfo {author} {\bibfnamefont {T.}~\bibnamefont {Martin}},\ and\
  \bibinfo {author} {\bibfnamefont {M.~N.}\ \bibnamefont {Kiselev}},\
  }\bibfield  {title} {\bibinfo {title} {Noises in a two-channel charge {K}ondo
  model},\ }\href {https://doi.org/10.1103/d25p-7jjq} {\bibfield  {journal}
  {\bibinfo  {journal} {Phys. Rev. B}\ }\textbf {\bibinfo {volume} {113}},\
  \bibinfo {pages} {075430} (\bibinfo {year} {2026})}\BibitemShut {NoStop}%
\bibitem [{\citenamefont {Zhang}\ \emph
  {et~al.}(2025{\natexlab{b}})\citenamefont {Zhang}, \citenamefont {Gornyi},\
  and\ \citenamefont {Gefen}}]{Zhang2025}%
  \BibitemOpen
  \bibfield  {author} {\bibinfo {author} {\bibfnamefont {G.}~\bibnamefont
  {Zhang}}, \bibinfo {author} {\bibfnamefont {I.}~\bibnamefont {Gornyi}},\ and\
  \bibinfo {author} {\bibfnamefont {Y.}~\bibnamefont {Gefen}},\ }\bibfield
  {title} {\bibinfo {title} {Landscapes of an out-of-equilibrium anyonic sea},\
  }\href {https://doi.org/10.1103/PhysRevLett.134.096303} {\bibfield  {journal}
  {\bibinfo  {journal} {Phys. Rev. Lett.}\ }\textbf {\bibinfo {volume} {134}},\
  \bibinfo {pages} {096303} (\bibinfo {year} {2025}{\natexlab{b}})}\BibitemShut
  {NoStop}%
\bibitem [{\citenamefont {Chowdhury}\ \emph {et~al.}(2022)\citenamefont
  {Chowdhury}, \citenamefont {Georges}, \citenamefont {Parcollet},\ and\
  \citenamefont {Sachdev}}]{Chowdhury2022}%
  \BibitemOpen
  \bibfield  {author} {\bibinfo {author} {\bibfnamefont {D.}~\bibnamefont
  {Chowdhury}}, \bibinfo {author} {\bibfnamefont {A.}~\bibnamefont {Georges}},
  \bibinfo {author} {\bibfnamefont {O.}~\bibnamefont {Parcollet}},\ and\
  \bibinfo {author} {\bibfnamefont {S.}~\bibnamefont {Sachdev}},\ }\bibfield
  {title} {\bibinfo {title} {Sachdev-{Y}e-{K}itaev models and beyond: Window
  into non-{F}ermi liquids},\ }\href
  {https://doi.org/10.1103/RevModPhys.94.035004} {\bibfield  {journal}
  {\bibinfo  {journal} {Rev. Mod. Phys.}\ }\textbf {\bibinfo {volume} {94}},\
  \bibinfo {pages} {035004} (\bibinfo {year} {2022})}\BibitemShut {NoStop}%
\bibitem [{\citenamefont {Pavlov}\ and\ \citenamefont
  {Kiselev}(2026{\natexlab{b}})}]{Pavlov2026b}%
  \BibitemOpen
  \bibfield  {author} {\bibinfo {author} {\bibfnamefont {A.~I.}\ \bibnamefont
  {Pavlov}}\ and\ \bibinfo {author} {\bibfnamefont {M.~N.}\ \bibnamefont
  {Kiselev}},\ }\bibfield  {title} {\bibinfo {title} {Noise signatures of a
  charged {S}achdev-{Y}e-{K}itaev dot in mesoscopic transport},\ }\href
  {https://doi.org/10.1103/plh5-5plf} {\bibfield  {journal} {\bibinfo
  {journal} {Phys. Rev. B}\ }\textbf {\bibinfo {volume} {113}},\ \bibinfo
  {pages} {125148} (\bibinfo {year} {2026}{\natexlab{b}})}\BibitemShut
  {NoStop}%
\bibitem [{\citenamefont {Karki}(2020)}]{Karki2020}%
  \BibitemOpen
  \bibfield  {author} {\bibinfo {author} {\bibfnamefont {D.~B.}\ \bibnamefont
  {Karki}},\ }\bibfield  {title} {\bibinfo {title} {Wiedemann-{F}ranz law in
  scattering theory revisited},\ }\href
  {https://doi.org/10.1103/PhysRevB.102.115423} {\bibfield  {journal} {\bibinfo
   {journal} {Phys. Rev. B}\ }\textbf {\bibinfo {volume} {102}},\ \bibinfo
  {pages} {115423} (\bibinfo {year} {2020})}\BibitemShut {NoStop}%
\bibitem [{\citenamefont {Zhang}\ \emph {et~al.}(2022)\citenamefont {Zhang},
  \citenamefont {Gornyi},\ and\ \citenamefont {Sp\aa{}nsl\"att}}]{Zhang2022}%
  \BibitemOpen
  \bibfield  {author} {\bibinfo {author} {\bibfnamefont {G.}~\bibnamefont
  {Zhang}}, \bibinfo {author} {\bibfnamefont {I.~V.}\ \bibnamefont {Gornyi}},\
  and\ \bibinfo {author} {\bibfnamefont {C.}~\bibnamefont {Sp\aa{}nsl\"att}},\
  }\bibfield  {title} {\bibinfo {title} {Delta-{$T$} noise for weak tunneling
  in one-dimensional systems: Interactions versus quantum statistics},\ }\href
  {https://doi.org/10.1103/PhysRevB.105.195423} {\bibfield  {journal} {\bibinfo
   {journal} {Phys. Rev. B}\ }\textbf {\bibinfo {volume} {105}},\ \bibinfo
  {pages} {195423} (\bibinfo {year} {2022})}\BibitemShut {NoStop}%
\bibitem [{\citenamefont {Kiselev}()}]{KiselevUn2}%
  \BibitemOpen
  \bibfield  {author} {\bibinfo {author} {\bibfnamefont {M.~N.}\ \bibnamefont
  {Kiselev}},\ }\bibfield  {title} {\bibinfo {title} {Universal scaling
  functions for a quantum transport through single-site and double-site charge
  {K}ondo circuits, {L}ecture notes in {P}hysics},\ }\bibinfo {note}
  {arXiv:2612.xxxxx}\BibitemShut {NoStop}%
\bibitem [{\citenamefont {Khveshchenko}(2020)}]{Khveshchenko2020}%
  \BibitemOpen
  \bibfield  {author} {\bibinfo {author} {\bibfnamefont {D.~V.}\ \bibnamefont
  {Khveshchenko}},\ }\bibfield  {title} {\bibinfo {title} {One {SYK} single
  electron transistor},\ }\href {https://doi.org/10.3952/physics.v60i3.4305}
  {\bibfield  {journal} {\bibinfo  {journal} {Lith. J. Phys.}\ }\textbf
  {\bibinfo {volume} {60}},\ \bibinfo {pages} {185} (\bibinfo {year}
  {2020})}\BibitemShut {NoStop}%
\bibitem [{\citenamefont {Chen}\ \emph {et~al.}(2018)\citenamefont {Chen},
  \citenamefont {Ilan}, \citenamefont {de~Juan}, \citenamefont {Pikulin},\ and\
  \citenamefont {Franz}}]{Chen2018}%
  \BibitemOpen
  \bibfield  {author} {\bibinfo {author} {\bibfnamefont {A.}~\bibnamefont
  {Chen}}, \bibinfo {author} {\bibfnamefont {R.}~\bibnamefont {Ilan}}, \bibinfo
  {author} {\bibfnamefont {F.}~\bibnamefont {de~Juan}}, \bibinfo {author}
  {\bibfnamefont {D.~I.}\ \bibnamefont {Pikulin}},\ and\ \bibinfo {author}
  {\bibfnamefont {M.}~\bibnamefont {Franz}},\ }\bibfield  {title} {\bibinfo
  {title} {Quantum holography in a graphene flake with an irregular boundary},\
  }\href {https://doi.org/10.1103/PhysRevLett.121.036403} {\bibfield  {journal}
  {\bibinfo  {journal} {Phys. Rev. Lett.}\ }\textbf {\bibinfo {volume} {121}},\
  \bibinfo {pages} {036403} (\bibinfo {year} {2018})}\BibitemShut {NoStop}%
\bibitem [{\citenamefont {Gnezdilov}\ \emph {et~al.}(2018)\citenamefont
  {Gnezdilov}, \citenamefont {Hutasoit},\ and\ \citenamefont
  {Beenakker}}]{Gnezdilov2018}%
  \BibitemOpen
  \bibfield  {author} {\bibinfo {author} {\bibfnamefont {N.~V.}\ \bibnamefont
  {Gnezdilov}}, \bibinfo {author} {\bibfnamefont {J.~A.}\ \bibnamefont
  {Hutasoit}},\ and\ \bibinfo {author} {\bibfnamefont {C.~W.~J.}\ \bibnamefont
  {Beenakker}},\ }\bibfield  {title} {\bibinfo {title} {Low-high voltage
  duality in tunneling spectroscopy of the {S}achdev-{Y}e-{K}itaev model},\
  }\href {https://doi.org/10.1103/PhysRevB.98.081413} {\bibfield  {journal}
  {\bibinfo  {journal} {Phys. Rev. B}\ }\textbf {\bibinfo {volume} {98}},\
  \bibinfo {pages} {081413} (\bibinfo {year} {2018})}\BibitemShut {NoStop}%
\bibitem [{\citenamefont {Can}\ \emph {et~al.}(2019)\citenamefont {Can},
  \citenamefont {Nica},\ and\ \citenamefont {Franz}}]{Can2019}%
  \BibitemOpen
  \bibfield  {author} {\bibinfo {author} {\bibfnamefont {O.}~\bibnamefont
  {Can}}, \bibinfo {author} {\bibfnamefont {E.~M.}\ \bibnamefont {Nica}},\ and\
  \bibinfo {author} {\bibfnamefont {M.}~\bibnamefont {Franz}},\ }\bibfield
  {title} {\bibinfo {title} {Charge transport in graphene-based mesoscopic
  realizations of {S}achdev-{Y}e-{K}itaev models},\ }\href
  {https://doi.org/10.1103/PhysRevB.99.045419} {\bibfield  {journal} {\bibinfo
  {journal} {Phys. Rev. B}\ }\textbf {\bibinfo {volume} {99}},\ \bibinfo
  {pages} {045419} (\bibinfo {year} {2019})}\BibitemShut {NoStop}%
\bibitem [{\citenamefont {Kruchkov}\ \emph {et~al.}(2020)\citenamefont
  {Kruchkov}, \citenamefont {Patel}, \citenamefont {Kim},\ and\ \citenamefont
  {Sachdev}}]{Kruchkov2019}%
  \BibitemOpen
  \bibfield  {author} {\bibinfo {author} {\bibfnamefont {A.}~\bibnamefont
  {Kruchkov}}, \bibinfo {author} {\bibfnamefont {A.~A.}\ \bibnamefont {Patel}},
  \bibinfo {author} {\bibfnamefont {P.}~\bibnamefont {Kim}},\ and\ \bibinfo
  {author} {\bibfnamefont {S.}~\bibnamefont {Sachdev}},\ }\bibfield  {title}
  {\bibinfo {title} {Thermoelectric power of {S}achdev-{Y}e-{K}itaev islands:
  Probing {B}ekenstein-{H}awking entropy in quantum matter experiments},\
  }\href {https://doi.org/10.1103/PhysRevB.101.205148} {\bibfield  {journal}
  {\bibinfo  {journal} {Phys. Rev. B}\ }\textbf {\bibinfo {volume} {101}},\
  \bibinfo {pages} {205148} (\bibinfo {year} {2020})}\BibitemShut {NoStop}%
\bibitem [{\citenamefont {Anderson}\ \emph {et~al.}(2024)\citenamefont
  {Anderson}, \citenamefont {Laitinen}, \citenamefont {Zimmerman},
  \citenamefont {Werkmeister}, \citenamefont {Shackleton}, \citenamefont
  {Kruchkov}, \citenamefont {Taniguchi}, \citenamefont {Watanabe},
  \citenamefont {Sachdev},\ and\ \citenamefont {Kim}}]{Anderson2024}%
  \BibitemOpen
  \bibfield  {author} {\bibinfo {author} {\bibfnamefont {L.~E.}\ \bibnamefont
  {Anderson}}, \bibinfo {author} {\bibfnamefont {A.}~\bibnamefont {Laitinen}},
  \bibinfo {author} {\bibfnamefont {A.}~\bibnamefont {Zimmerman}}, \bibinfo
  {author} {\bibfnamefont {T.}~\bibnamefont {Werkmeister}}, \bibinfo {author}
  {\bibfnamefont {H.}~\bibnamefont {Shackleton}}, \bibinfo {author}
  {\bibfnamefont {A.}~\bibnamefont {Kruchkov}}, \bibinfo {author}
  {\bibfnamefont {T.}~\bibnamefont {Taniguchi}}, \bibinfo {author}
  {\bibfnamefont {K.}~\bibnamefont {Watanabe}}, \bibinfo {author}
  {\bibfnamefont {S.}~\bibnamefont {Sachdev}},\ and\ \bibinfo {author}
  {\bibfnamefont {P.}~\bibnamefont {Kim}},\ }\bibfield  {title} {\bibinfo
  {title} {Magneto-thermoelectric transport in graphene quantum dot with strong
  correlations},\ }\href {https://doi.org/10.1103/PhysRevLett.132.246502}
  {\bibfield  {journal} {\bibinfo  {journal} {Phys. Rev. Lett.}\ }\textbf
  {\bibinfo {volume} {132}},\ \bibinfo {pages} {246502} (\bibinfo {year}
  {2024})}\BibitemShut {NoStop}%
\bibitem [{\citenamefont {Efremov}\ \emph {et~al.}(2019)\citenamefont
  {Efremov}, \citenamefont {Shtyk}, \citenamefont {Rost}, \citenamefont
  {Chamon}, \citenamefont {Mackenzie},\ and\ \citenamefont
  {Betouras}}]{Efremov2019}%
  \BibitemOpen
  \bibfield  {author} {\bibinfo {author} {\bibfnamefont {D.~V.}\ \bibnamefont
  {Efremov}}, \bibinfo {author} {\bibfnamefont {A.}~\bibnamefont {Shtyk}},
  \bibinfo {author} {\bibfnamefont {A.~W.}\ \bibnamefont {Rost}}, \bibinfo
  {author} {\bibfnamefont {C.}~\bibnamefont {Chamon}}, \bibinfo {author}
  {\bibfnamefont {A.~P.}\ \bibnamefont {Mackenzie}},\ and\ \bibinfo {author}
  {\bibfnamefont {J.~J.}\ \bibnamefont {Betouras}},\ }\bibfield  {title}
  {\bibinfo {title} {Multicritical {F}ermi surface topological transitions},\
  }\href {https://doi.org/10.1103/PhysRevLett.123.207202} {\bibfield  {journal}
  {\bibinfo  {journal} {Phys. Rev. Lett.}\ }\textbf {\bibinfo {volume} {123}},\
  \bibinfo {pages} {207202} (\bibinfo {year} {2019})}\BibitemShut {NoStop}%
\bibitem [{\citenamefont {Chandrasekaran}\ \emph {et~al.}(2020)\citenamefont
  {Chandrasekaran}, \citenamefont {Shtyk}, \citenamefont {Betouras},\ and\
  \citenamefont {Chamon}}]{Chandrasekaran2020}%
  \BibitemOpen
  \bibfield  {author} {\bibinfo {author} {\bibfnamefont {A.}~\bibnamefont
  {Chandrasekaran}}, \bibinfo {author} {\bibfnamefont {A.}~\bibnamefont
  {Shtyk}}, \bibinfo {author} {\bibfnamefont {J.~J.}\ \bibnamefont
  {Betouras}},\ and\ \bibinfo {author} {\bibfnamefont {C.}~\bibnamefont
  {Chamon}},\ }\bibfield  {title} {\bibinfo {title} {Catastrophe theory
  classification of {F}ermi surface topological transitions in two
  dimensions},\ }\href {https://doi.org/10.1103/PhysRevResearch.2.013355}
  {\bibfield  {journal} {\bibinfo  {journal} {Phys. Rev. Res.}\ }\textbf
  {\bibinfo {volume} {2}},\ \bibinfo {pages} {013355} (\bibinfo {year}
  {2020})}\BibitemShut {NoStop}%
\bibitem [{\citenamefont {Yuan}\ and\ \citenamefont {Fu}(2020)}]{Yuan2020}%
  \BibitemOpen
  \bibfield  {author} {\bibinfo {author} {\bibfnamefont {N.~F.~Q.}\
  \bibnamefont {Yuan}}\ and\ \bibinfo {author} {\bibfnamefont {L.}~\bibnamefont
  {Fu}},\ }\bibfield  {title} {\bibinfo {title} {Classification of critical
  points in energy bands based on topology, scaling, and symmetry},\ }\href
  {https://doi.org/10.1103/PhysRevB.101.125120} {\bibfield  {journal} {\bibinfo
   {journal} {Phys. Rev. B}\ }\textbf {\bibinfo {volume} {101}},\ \bibinfo
  {pages} {125120} (\bibinfo {year} {2020})}\BibitemShut {NoStop}%
\bibitem [{\citenamefont {Zervou}\ \emph {et~al.}(2023)\citenamefont {Zervou},
  \citenamefont {Efremov},\ and\ \citenamefont {Betouras}}]{Zervou2023}%
  \BibitemOpen
  \bibfield  {author} {\bibinfo {author} {\bibfnamefont {A.}~\bibnamefont
  {Zervou}}, \bibinfo {author} {\bibfnamefont {D.~V.}\ \bibnamefont
  {Efremov}},\ and\ \bibinfo {author} {\bibfnamefont {J.~J.}\ \bibnamefont
  {Betouras}},\ }\bibfield  {title} {\bibinfo {title} {Fate of density waves in
  the presence of a higher-order van {H}ove singularity},\ }\href
  {https://doi.org/10.1103/PhysRevResearch.5.L042006} {\bibfield  {journal}
  {\bibinfo  {journal} {Phys. Rev. Res.}\ }\textbf {\bibinfo {volume} {5}},\
  \bibinfo {pages} {L042006} (\bibinfo {year} {2023})}\BibitemShut {NoStop}%
\bibitem [{\citenamefont {Costi}\ and\ \citenamefont {Zlati{\ifmmode
  \acute{c}\else \'{c}\fi{}}}(2010)}]{Costi2010}%
  \BibitemOpen
  \bibfield  {author} {\bibinfo {author} {\bibfnamefont {T.~A.}\ \bibnamefont
  {Costi}}\ and\ \bibinfo {author} {\bibfnamefont {V.}~\bibnamefont
  {Zlati{\ifmmode \acute{c}\else \'{c}\fi{}}}},\ }\bibfield  {title} {\bibinfo
  {title} {Thermoelectric transport through strongly correlated quantum dots},\
  }\href {https://doi.org/10.1103/PhysRevB.81.235127} {\bibfield  {journal}
  {\bibinfo  {journal} {Phys. Rev. B}\ }\textbf {\bibinfo {volume} {81}},\
  \bibinfo {pages} {235127} (\bibinfo {year} {2010})}\BibitemShut {NoStop}%
\bibitem [{\citenamefont {Nguyen}\ and\ \citenamefont
  {Kiselev}(2018)}]{Nguyen2018}%
  \BibitemOpen
  \bibfield  {author} {\bibinfo {author} {\bibfnamefont {T.~K.~T.}\
  \bibnamefont {Nguyen}}\ and\ \bibinfo {author} {\bibfnamefont {M.~N.}\
  \bibnamefont {Kiselev}},\ }\bibfield  {title} {\bibinfo {title} {Seebeck
  effect on a weak link between {F}ermi and non-{F}ermi liquids},\ }\href
  {https://doi.org/10.1103/PhysRevB.97.085403} {\bibfield  {journal} {\bibinfo
  {journal} {Phys. Rev. B}\ }\textbf {\bibinfo {volume} {97}},\ \bibinfo
  {pages} {085403} (\bibinfo {year} {2018})}\BibitemShut {NoStop}%
\bibitem [{\citenamefont {Nguyen}\ and\ \citenamefont
  {Kiselev}(2022)}]{Nguyen2022}%
  \BibitemOpen
  \bibfield  {author} {\bibinfo {author} {\bibfnamefont {T.~K.~T.}\
  \bibnamefont {Nguyen}}\ and\ \bibinfo {author} {\bibfnamefont {M.~N.}\
  \bibnamefont {Kiselev}},\ }\bibfield  {title} {\bibinfo {title} {Heat
  conductance oscillations in two weakly connected charge {K}ondo circuits},\
  }\href {https://doi.org/10.15625/0868-3166/17169} {\bibfield  {journal}
  {\bibinfo  {journal} {Comm. Phys.}\ }\textbf {\bibinfo {volume} {32}},\
  \bibinfo {pages} {331} (\bibinfo {year} {2022})}\BibitemShut {NoStop}%
\bibitem [{\citenamefont {Bagrets}\ \emph {et~al.}(2016)\citenamefont
  {Bagrets}, \citenamefont {Altland},\ and\ \citenamefont
  {Kamenev}}]{Bagrets2016}%
  \BibitemOpen
  \bibfield  {author} {\bibinfo {author} {\bibfnamefont {D.}~\bibnamefont
  {Bagrets}}, \bibinfo {author} {\bibfnamefont {A.}~\bibnamefont {Altland}},\
  and\ \bibinfo {author} {\bibfnamefont {A.}~\bibnamefont {Kamenev}},\
  }\bibfield  {title} {\bibinfo {title} {Sachdev-{Y}e-{K}itaev model as
  {L}iouville quantum mechanics},\ }\href
  {https://doi.org/10.1016/j.nuclphysb.2016.08.002} {\bibfield  {journal}
  {\bibinfo  {journal} {Nuclear Physics B}\ }\textbf {\bibinfo {volume}
  {911}},\ \bibinfo {pages} {191 } (\bibinfo {year} {2016})}\BibitemShut
  {NoStop}%
\bibitem [{\citenamefont {Maldacena}\ and\ \citenamefont
  {Stanford}(2016)}]{Maldacena2016}%
  \BibitemOpen
  \bibfield  {author} {\bibinfo {author} {\bibfnamefont {J.}~\bibnamefont
  {Maldacena}}\ and\ \bibinfo {author} {\bibfnamefont {D.}~\bibnamefont
  {Stanford}},\ }\bibfield  {title} {\bibinfo {title} {Remarks on the
  {S}achdev-{Y}e-{K}itaev model},\ }\href
  {https://doi.org/10.1103/PhysRevD.94.106002} {\bibfield  {journal} {\bibinfo
  {journal} {Phys. Rev. D}\ }\textbf {\bibinfo {volume} {94}},\ \bibinfo
  {pages} {106002} (\bibinfo {year} {2016})}\BibitemShut {NoStop}%
\bibitem [{\citenamefont {Mertens}\ \emph {et~al.}(2017)\citenamefont
  {Mertens}, \citenamefont {Turiaci},\ and\ \citenamefont
  {Verlinde}}]{Mertens2017}%
  \BibitemOpen
  \bibfield  {author} {\bibinfo {author} {\bibfnamefont {T.~G.}\ \bibnamefont
  {Mertens}}, \bibinfo {author} {\bibfnamefont {G.~J.}\ \bibnamefont
  {Turiaci}},\ and\ \bibinfo {author} {\bibfnamefont {H.~L.}\ \bibnamefont
  {Verlinde}},\ }\bibfield  {title} {\bibinfo {title} {Solving the {S}chwarzian
  via the conformal bootstrap},\ }\href
  {https://doi.org/10.1007/jhep08(2017)136} {\bibfield  {journal} {\bibinfo
  {journal} {J. High Energ. Phys.}\ }\textbf {\bibinfo {volume} {2017}}\bibinfo
   {number} { (8)},\ \bibinfo {pages} {136}}\BibitemShut {NoStop}%
\end{thebibliography}%
\onecolumngrid
\appendix
\section{Transport coefficients}
\label{sec:appA}
In this section, we provide derivations of the transport coefficients (\ref{LCoeff}) for two arbitrary systems coupled through a tunnel junction. \\
The Onsager transport integrals \cite{Costi2010, Pavlov2026b} are 
\begin{align} \label{Lint}
    &\mathcal{L}_n=\frac{1}{4T}\int_{-\infty}^{\infty}d\varepsilon\mathcal{T}(\varepsilon,0)\frac{\varepsilon^n}{\cosh^2\left(\frac{\varepsilon}{2T}\right)}, \, n=0,1,2.&
\end{align}
The transmission coefficient is given by the DOS of the systems, $\mathcal{T}(\varepsilon,0)=G_C\nu_L(\varepsilon)\nu_R(\varepsilon)$ (with $G_C=2\pi |t|^2$). Plugging the densities of states expressed through the real time Green's functions (\ref{DoSt}), we have
\begin{align} \nonumber
\mathcal{L}_n &=\frac{G_C}{4\pi^2 T}\int d\varepsilon dt_1dt_2\varepsilon^n e^{\textit{i}\varepsilon(t_1+t_2)}\mathcal{G}_L\left(\frac{1}{2T}+\textit{i}t_1\right)\mathcal{G}_R\left(\frac{1}{2T}+\textit{i}t_2\right)&\\ \nonumber &=\frac{G_C}{2\pi T}\int dt_1dt_2 (-\textit{i})^n\delta^{(n)}(t_1+t_2)\mathcal{G}_L\left(\frac{1}{2T}+\textit{i}t_1\right)\mathcal{G}_R\left(\frac{1}{2T}+\textit{i}t_2\right)&\\&=\frac{G_C}{2\pi T}\int dt \mathcal{G}_L\left(\frac{1}{2T}+\textit{i}t\right)\left(-\textit{i}\partial_t\right)^n\mathcal{G}_R\left(\frac{1}{2T}-\textit{i}t\right),&
\end{align}
where $\delta^{(n)}(t)$ is $n$-th derivative of the delta-function. Integrating the $\delta$-function out, we come to Eq. (\ref{transportingetrals}). Note that the $\delta$-function structure imposes locality on the currents within the time-domain. These expressions can be further symmetrized with respect to taking derivatives on the correlators of the left and right systems. In this case, the thermoelectric coefficient $G_T=\frac{1}{T}\mathcal{L}_1$ takes the form
\begin{align}
    \mathcal{L}_1=-\frac{\textit{i}G_C}{4 \pi T}\int dt W_t\left[\mathcal{G}_L\left(\frac{1}{2T}+\textit{i}t\right),\mathcal{G}_R\left(\frac{1}{2T}-\textit{i}t\right)\right],
\end{align}
we introduced here the Wronskian $W_t\left[\mathcal{G}_L, \mathcal{G}_R\right]=\begin{vmatrix} \mathcal{G}_L & \mathcal{G}_R\\ \partial_t\mathcal{G}_L & \partial_t\mathcal{G}_R \end{vmatrix}$. This reproduces the Wronskian expression of \cite{Nguyen2018, Nguyen2022} for thermoelectricity derived in the context of charge Kondo systems \cite{Andreev2002}. Similarly, the symmetrized form of the heat conductance integral ($G_H=\frac{1}{T}\mathcal{L}_2$) is
\begin{align}
    &\mathcal{L}_2=-\frac{G_C}{4\pi T}\int dt\left[\mathcal{G}_L\left(\frac{1}{2T}+\textit{i}t\right)\partial^2_{t}\mathcal{G}_R\left(\frac{1}{2T}-\textit{i}t\right)+\mathcal{G}_R\left(\frac{1}{2T}-\textit{i}t\right)\partial^2_{t}\mathcal{G}_L\left(\frac{1}{2T}+\textit{i}t\right)\right]=&\\ 
    \nonumber
    &\frac{G_C}{8\pi T}\int dt\left[2\mathcal{G}_{L,t}^{\,\prime}\left(\frac{1}{2T}+\textit{i}t\right)\mathcal{G}_{R,t}^{\,\prime}\left(\frac{1}{2T}-\textit{i}t\right)-\mathcal{G}_L\left(\frac{1}{2T}+\textit{i}t\right)\mathcal{G}_{R,tt}^{\,\prime\prime}\left(\frac{1}{2T}-\textit{i}t\right)-\mathcal{G}_{L,tt}^{\,\prime\prime}\left(\frac{1}{2T}+\textit{i}t\right)\mathcal{G}_R\left(\frac{1}{2T}-\textit{i}t\right)\right],&
\end{align}
where we denoted $\mathcal{G}_{L/R,t}^{\prime}\equiv \partial_t\mathcal{G}_{L/R}\left(\frac{1}{2T}\pm \textit{i}t\right)$ the partial derivative with respect to $t$. These expressions are identities (up to boundary terms in integrations by parts, which vanish at least for finite temperatures) and produce equivalent results. E. g., they reproduce the heat conductance expression for transport between two charge Kondo circuits \cite{Kiselev2023}.

Let us now assume the conformal scalings for both correlators tuned into the particle-hole symmetric regimes Eq. (\ref{GFconf}),
\begin{align} \label{ConfAns}
\mathcal{G}_L\left(\frac{1}{2T}+\textit{i}t\right)=-\left(\frac{\pi T}{\cosh(\pi Tt)}\right)^{\alpha},\,\,\,\mathcal{G}_R\left(\frac{1}{2T}+\textit{i}t\right)=-\left(\frac{\pi T}{\cosh(\pi Tt)}\right)^{\beta}.
\end{align}
The straightforward evaluation of Eq. (\ref{transportingetrals}) with these correlators produces heat and charge conductance
\begin{align} \label{L0conf}
    &\mathcal{L}_0=\frac{G_C(\pi T)^{\alpha+\beta-2}}{2}\int \frac{dz}{\cosh^{\alpha+\beta}z}=\frac{G_C\sqrt{\pi}(\pi T)^{\alpha+\beta-2}}{\alpha+\beta}\frac{\Gamma\left(\frac{\alpha+\beta}{2}+1\right)}{\Gamma\left(\frac{\alpha+\beta+1}{2}\right)},&\\ 
    &\mathcal{L}_2=\frac{G_C(\pi T)^{\alpha+\beta}}{4}\int \frac{dz}{\cosh^{\alpha+\beta+2}z} \left(\alpha+\alpha^2+\beta+\beta^2-(\alpha^2+\beta^2)\cosh^2z\right)=\frac{G_C\sqrt{\pi}(\pi T)^{\alpha+\beta}\,\alpha\beta}{(\alpha+\beta)(1+\alpha+\beta)}\frac{\Gamma\left(\frac{\alpha+\beta}{2}+1\right)}{\Gamma\left(\frac{\alpha+\beta+1}{2}\right)}.&
\end{align}
The ratio between these two coefficients gives Eq. (\ref{RL})
\begin{align} \label{L2L0}
\frac{\mathcal{L}_2}{T^2\mathcal{L}_0}=\frac{\pi^2}{3}\frac{3\alpha \beta}{1+\alpha+\beta}.
\end{align}
\section{FL-nFL junction}
\label{sec:appB}
In this Appendix, we give the explicit time-dependent forms of the excess noise factors discussed in the main text, and show how these noise terms change under a shift of biases. In the FL-nFL limit, we directly reproduce the expressions for all kinds of noise that were derived in \cite{Pavlov2025a}.

We start with expressing the Wronskian formulas (\ref{Nl}), (\ref{WT}) through the real-time Green's functions.
The derivative of the DOS with respect to energy and temperature for both systems ($j=L,R$) can be calculated directly from Eq. (\ref{DoSt}),
\begin{align}
    \nu_{j\, \varepsilon}^{\prime}(\varepsilon)=-\frac{1}{2\pi T}\sinh\left(\frac{\varepsilon}{2T}\right)\int dt \mathcal{G}_j\left(\frac{1}{2T}+\textit{i}t\right)e^{\textit{i}\varepsilon t}-\frac{\textit{i}}{\pi}\cosh\left(\frac{\varepsilon}{2T}\right)\int dt \mathcal{G}_j\left(\frac{1}{2T}+\textit{i}t\right)t e^{\textit{i}\varepsilon t}.
\end{align}
\begin{align} \label{DoSdT}
    \nu_{j\, T}^{\prime}(\varepsilon)=\frac{\varepsilon}{2\pi T^2}\sinh\left(\frac{\varepsilon}{2T}\right)\int dt \mathcal{G}_j\left(\frac{1}{2T}+\textit{i}t\right)e^{\textit{i}\varepsilon t}-\frac{1}{\pi}\cosh\left(\frac{\varepsilon}{2T}\right)\int dt \mathcal{G}^{\,\prime}_{jT}\left(\frac{1}{2T}+\textit{i}t\right) e^{\textit{i}\varepsilon t}.
\end{align}
The first term in these expressions can be neglected, as it will cancel out in the Wronskians, so only the second term matters. The derivative $\mathcal{G}_{R/L\, T}^{\prime}$ is taken with respect to temperature $T$. The linear-in-bias noise coefficients Eqs. (\ref{Nl}), (\ref{WT}) become
\begin{align} \nonumber
    \mathcal{W}^V_l&=-\frac{(-\textit{i})^{l+1}G_C}{2\pi }\int dt_1dt_2 \delta^{(l)}(t_1+t_2)\left(t_2-t_1\right)\mathcal{G}_L\left(\frac{1}{2T}+\textit{i}t_1\right)\mathcal{G}_R\left(\frac{1}{2T}+\textit{i}t_2\right)&\\ \label{Nexpr}
    &=\frac{\textit{i}^{l+1}G_C}{2\pi}\int dt \mathcal{G}_L\left(\frac{1}{2T}+\textit{i}t\right)\left. \partial^l_{\tau}\left[(\tau-2t)\mathcal{G}_R\left(\frac{1}{2T}+\textit{i}(\tau-t)\right)\right]\right\vert_{\tau=0},&
\end{align}
\begin{align} \nonumber
    \mathcal{W}_l^T&=\frac{(-\textit{i})^{l}G_C}{2\pi}\int dt_1dt_2 \delta^{(l)}(t_1+t_2)\left[\mathcal{G}_L\left(\frac{1}{2T}+\textit{i}t_1\right)\mathcal{G}_{R\,T}^{\,\prime}\left(\frac{1}{2T}+\textit{i}t_2\right)-\mathcal{G}_{L\,T}^{\,\prime}\left(\frac{1}{2T}+\textit{i}t_1\right)\mathcal{G}_R\left(\frac{1}{2T}+\textit{i}t_2\right)\right]&\\ \label{WTsym}
   & =\frac{(-\textit{i})^lG_C}{2\pi}\int dt \left[\mathcal{G}_L\left(\frac{1}{2T}+\textit{i}t\right)\partial^l_{t} \mathcal{G}^{\,\prime}_{RT}\left(\frac{1}{2T}-\textit{i}t\right)-\mathcal{G}^{\,\prime}_{LT}\left(\frac{1}{2T}+\textit{i}t\right)\partial^l_{t} \mathcal{G}_{R}\left(\frac{1}{2T}-\textit{i}t\right) \right] .&
\end{align}
Note that, similar to the currents, the delta-functions in these terms enforce locality of both coefficients in time. \\
Further, we explicitly show how these general formulas for noise with the symmetrized biases are reduced to known noise coefficients when one of the
 systems (e.g., Right) is a Fermi liquid. These results are given in two subsections below, where we consider different kinds of shot noise and delta-T noise separately.
\subsubsection{Shot noise, nFL-FL limit}
The choice of variables $\tau=t_1+t_2$, $t=t_1$ in Eq. (\ref{Nexpr}) immediately reproduces as a limiting case the noise formulas derived in \cite{Pavlov2025a, Pavlov2026b} for a Fermi-liquid contact connected to a nFL system. Indeed, by assuming that the right system is a Fermi-liquid with particle-hole symmetry, we have $\mathcal{G}_R=-\frac{\pi T}{\cosh(\pi T t)}$. We denote the transmission coefficient due to the left system as $\mathcal{T}_L=G_C\mathcal{G}_L$ to facilitate a direct comparison with the expressions given in \cite{Pavlov2025a, Pavlov2026b} by means of Eq. (\ref{ExcessNoise}). For the charge shot noise, we have
\begin{align}
    &\mathcal{W}^V_0=\textit{i}T \int dt\frac{t}{\cosh(\pi T t)}\mathcal{T}_L\left(\frac{1}{2T}+\textit{i}t\right),&\\
    &\frac{\partial \Delta S_c^V}{\partial V}=\mathcal{W}_0^V.&
\end{align}
Similarly, we obtain for the mixed shot noise
\begin{align}
    \label{N1V}
    &\mathcal{W}_1^V=-\pi T^2\int dt \frac{t\sinh(\pi Tt)}{\cosh^2(\pi T t)}\mathcal{T}_L\left(\frac{1}{2T}+\textit{i}t\right)-T\mathcal{L}_0,&\\
    &\frac{\partial \Delta S_m^V}{\partial V}=\mathcal{W}_1^V-T\mathcal{L}_0=-T\int dt\frac{\pi Tt\sinh(\pi Tt)}{\cosh^2(\pi Tt)}\mathcal{T}_L\left(\frac{1}{2T}+\textit{i}t\right)+T\int dt \frac{1}{\cosh(\pi T t)}\mathcal{T}_L\left(\frac{1}{2T}+\textit{i}t\right).&
\end{align}
The heat shot noise is given by
\begin{align} \label{N2V}
    &\mathcal{W}_2^V=\textit{i}\pi T^2\int dt\left(\frac{2\pi Tt}{\cosh^3(\pi Tt)}+\frac{\sinh(\pi Tt)}{\cosh^2(\pi Tt)}-\frac{\pi Tt}{\cosh(\pi Tt)}\right)\mathcal{T}_L\left(\frac{1}{2T}+\textit{i}t\right),&\\
    &\frac{\partial \Delta S_h^V}{\partial V}=\mathcal{W}_2^V-2T\mathcal{L}_1=\textit{i}\pi T^2\int dt\left(\frac{2\pi Tt}{\cosh^3(\pi Tt)}-\frac{\pi Tt}{\cosh(\pi Tt)}+\frac{2\sinh(\pi T t)}{\cosh^2(\pi T t)}\right)\mathcal{T}_L\left(\frac{1}{2T}+\textit{i}t\right),&
\end{align}
\subsubsection{Delta-$T$ noise, nFL-FL limit}
For the thermal bias noise, the comparison is more subtle than in the voltage-driven case, as the contributions from the Johnson-Nyquist and delta-$T$ noise mix due to redefinition of the reference temperature.\\
Let us express the full linear-response noise through the equilibrium noise probed in the left lead ($T=T_L-\frac{\Delta T}{2}$):
\begin{align} \nonumber
&2T\mathcal{L}_l(T)-\Delta TW_l^T(T)=2\left(T_L-\frac{\Delta T}{2}\right)\mathcal{L}_l\left(T_L-\frac{\Delta T}{2}\right)-\Delta T\mathcal{W}_l^T(T_L)=2T_L\mathcal{L}_l(T_L)-&\\ \nonumber
&\frac{\Delta TG_C}{4}\int d\varepsilon \frac{\varepsilon^l}{\cosh^2\left(\frac{\varepsilon}{2T_L}\right)}\left(\nu_L\nu_R^{\prime}+\nu_L^{\prime}\nu_R+\frac{\varepsilon}{T_L^2}\tanh\left(\frac{\varepsilon}{2T_L}\right)\nu_L\nu_R\right)-\frac{\Delta T G_C}{4}\int d \varepsilon\frac{\varepsilon^l}{\cosh^2\left(\frac{\varepsilon}{2T_L}\right)}\left(\nu_L\nu_R^{\prime}-\nu_L^{\prime}\nu_R\right)&\\ 
& =2T_L\mathcal{L}_l(T_L)-\frac{\Delta TG_C}{4}\int d\varepsilon \frac{\varepsilon^l}{\cosh^2\left(\frac{\varepsilon}{2T_L}\right)}\left[\frac{\varepsilon}{T_L^2}\tanh\left(\frac{\varepsilon}{2T_L}\right)\nu_L\nu_R +2\nu_L\nu_R^{\prime}\right],& \label{TnoiseFl}
\end{align}
primes denote the derivatives with respect to temperature $T_L$.\\
The change of the reference temperature can be formulated in a concise form using the upper line of Eq. (\ref{TnoiseFl}) and the equilibrium noise relation $S^{JN}_l=2T\mathcal{L}_l$,
\begin{align} \label{JNshift}
\left.\frac{\partial S_l}{\partial (\Delta T)}\right\vert_{T_L}=\left.\frac{\partial S_l}{\partial (\Delta T)}\right\vert_{T}-\frac{1}{2}\partial_T S^{JN}_l(T).
\end{align}
If the Right lead is the Fermi liquid, the last term in the square brackets of Eq. (\ref{TnoiseFl}) vanishes ($\nu_R^{\prime}=0$). The remaining term in the bracket reproduces the delta-T noises in a nFL-FL junction in the energy representation derived in \cite{Pavlov2025a, Pavlov2026b} (up to a choice of applied biases).

For completeness, we provide below explicit forms of all $W_l^T$ for the nFL-FL junction using Eq. (\ref{WTsym}). For that, it's useful to connect the time and temperature derivatives of the conformal two-point correlators (\ref{GFconf}) assuming particle-hole symmetry for simplicity,
\begin{align} \label{TVrelation_t}
T\partial_T G_R(t,T)=t\partial_t G_R(t,T)+\alpha G_R(t,T),
\end{align}
where $\alpha=1$ for Fermi liquid. In the most general case, finite spectral asymmetry may add an additional term to that equality. However, it remains unaffected as long as in Eq. (\ref{GFconf}) $f(\pi Tt,\varepsilon)$ contains time $t$ and temperature $T$ only in combination $T t$. Furthermore, the conformal scaling is not strictly required for Eq. (\ref{TVrelation_t}) and the resulting resiprocity to hold. A similar relation can be obtained for \textit{nearly conformal} theories \cite{Bagrets2016, Maldacena2016, Mertens2017} where the time-dependence of the correlator still appears through $\pi T t$ and additional powers of $T$ appear as simple prefactors. The Wronskians (\ref{WTsym}) become
\begin{align} \nonumber
\mathcal{W}_l^T&=\frac{(-\textit{i})^l}{2\pi}\int d\tau dt \delta^{(l)}(\tau)\left[\mathcal{T}_L\left(\frac{1}{2T}+\textit{i}t\right)\left(\frac{\tau-t}{T}\partial_{\tau}\mathcal{G}_R\left(\frac{1}{2T}+\textit{i}(\tau-t)\right)+\frac{\alpha}{T}\mathcal{G}_R\left(\frac{1}{2T}+\textit{i}(\tau-t)\right)\right)\right.&\\
&\left.-\mathcal{T}_{LT}^{\, \prime}\left(\frac{1}{2T}+\textit{i}t\right)\mathcal{G}_R\left(\frac{1}{2T}+\textit{i}(\tau-t)\right)  \right]. &
\end{align}
Explicitly,
\begin{align} \label{N0T}
\mathcal{W}_0^T=-\int dt\left[\mathcal{T}_L\left(\frac{1}{2T}+\textit{i}t\right)\frac{1}{2\cosh(\pi T t)}\left(1-\pi T t\tanh(\pi T t)\right)-\mathcal{T}_{LT}^{\,\prime}\left(\frac{1}{2T}+\textit{i}t\right)\frac{ T}{2\cosh(\pi T t)}\right],
\end{align}
\begin{align} \nonumber
\mathcal{W}_1^T=&\textit{i}\pi T\int dt\mathcal{T}_L\left(\frac{1}{2T}+\textit{i}t\right) \left[\frac{\pi T t}{2\cosh(\pi T t)}-\frac{\pi T t}{\cosh^3(\pi T t)}-\frac{\sinh(\pi T t)}{\cosh^2(\pi T t)}\right]+&\\
& \textit{i}\pi T^2\int dt \mathcal{T}^{\,\prime}_{LT}\left(\frac{1}{2T}+\textit{i}t\right)\frac{ \sinh(\pi T t)}{2\cosh^2(\pi T t)},& \label{N1T}
\end{align}
\begin{align} \nonumber
\mathcal{W}_2^T&=\pi^2 T^2\int dt \mathcal{T}_L\left(\frac{1}{2T}+\textit{i}t\right)\left[\frac{\pi T t\sinh(\pi T t)(5-\sinh^2(\pi T t))-3(1-\sinh^2(\pi T t))\cosh(\pi T t)}{2\cosh^4(\pi T t)} \right]&\\
&-\pi^2T^3\int dt \mathcal{T}_{LT}^{\,\prime} \left(\frac{1}{2T}+\textit{i}t\right)\frac{\cosh^2(\pi T t)-2}{2\cosh^3(\pi T t)}.&
\end{align}
One can immediately see some similarities of the integration kernels between Eq. (\ref{N1V}) and Eq. (\ref{N0T}), between
Eq. (\ref{N2V}) and Eq. (\ref{N1T}). This is due to the underlying reciprocity relations between the pairs of charge delta-T and mixed shot noise, mixed delta-T and heat shot noise, which we discuss in Section \ref{sec:reciprocity}.
\section{Asymmetric bias}
\label{sec:AppC}
In this section, we consider the right system to be a probe that is used to investigate the left system. The temperature and chemical potential of the left system are held fixed and used as reference values, while the biases are applied to the right system (the probe): $T=T_L$, $T_R=T-\Delta T$, $\mu_L=0$, $\mu_R=-V$. 
Denoting the right system as a probe also means that the measurements are taken there. This modifies Eq. (\ref{ExcessNoise}) to
\begin{align} \label{modSV}
    \Delta S_l^V=V\left(\mathcal{W}_l^V+l\, T\mathcal{L}_{l-1}\right)
\end{align}
and leaves Eq. (\ref{WT}) unchanged. This modifies the ratio Eq. (\ref{SmV}) to
\begin{align} \label{SmVb}
    \frac{\delta S_m^V}{T\mathcal{L}_0}=\frac{\alpha-\beta}{\alpha+\beta}+1=\frac{2\beta}{\alpha+\beta}.
\end{align}
The connection between noises in two reference frames (\ref{JNshift}) allows us to write
\begin{align} \label{modST}
\Delta S_l^{\Delta T}=-\Delta T \mathcal{W}_l^T-\Delta T\partial_T(T\mathcal{L}_l),
\end{align}
so we have due to Eqs. (\ref{L0conf})-(\ref{L2L0})
\begin{align} \label{ScTb}
    \frac{\delta S_c^T}{\mathcal{L}_0}=\frac{(\beta-\alpha)(\alpha+\beta-1)}{\alpha+\beta}-(\alpha+\beta-1)=-\frac{2\beta(\alpha +\beta-1)}{\alpha+\beta},
\end{align}
\begin{align} \label{ShTb}
    \frac{\delta S_h^T}{T^2\mathcal{L}_0}=\pi^2\frac{\alpha\beta(\alpha-\beta)(\alpha+\beta-2)}{(\alpha+\beta)(\alpha+\beta+2)}-\pi^2 \alpha\beta=-\pi^2\frac{2\alpha \beta(\beta^2+\alpha\beta+2\alpha)}{(\alpha+\beta)(\alpha+\beta+2)}.
\end{align}
For $\beta=1$, ratios (\ref{ScTb}) and (\ref{ShTb}) exactly reproduce the universal ratios reported in \cite{Pavlov2025a} for a metallic STM tip probing a conformal nFL system. The sign is different due to a different temperature-bias sign convention.

The noise reciprocity relations are also straightforwardly obtained from the Wronskians relation (\ref{Wreciprocity}) and Eqs. (\ref{modSV}), (\ref{modST}), producing
\begin{align} \label{reciprC}
\delta S_{l+1}^{V}-T\delta S_l^{T}=(\beta+l)S_l^{JN}. 
\end{align}
Note that charge mixed noise (\ref{SmVb}) and charge delta-T noise (\ref{ScTb}) satisfy this constraint.

\end{document}